\documentclass{aa}  

\usepackage{graphicx}
\usepackage{txfonts}
\usepackage{lipsum}
\usepackage{subcaption}         % necessary for continued figures, example in section 3
\usepackage{lscape}             % to rotate a single page table, example in appendix.
\usepackage{placeins}           % useful with \FloatBarrier, to keep 
\usepackage{amsfonts}

\usepackage{graphicx}	% Including figure files
\usepackage{amsmath}	% Advanced maths commands
\usepackage{bm}
\usepackage{booktabs}
\usepackage{xcolor}

\newcommand{\chg}[1]{#1} %{\ifmmode{#1}\else{\boldmath\bfseries #1}\fi}

\newcommand{\Msun}{M_\odot}
\newcommand{\Mgas}{M_{\rm gas}}

\newcommand{\Mdot}{\dot{M}}
\newcommand{\Mdust}{M_{\rm dust}}
\newcommand{\Mdustk}{M_{{\rm dust},k}}

\newcommand{\tev}{t_{\rm ev}}

\newcommand{\tauref}{\tau_{\rm rate,0}}
\newcommand{\tausf}{\tau_{\rm decay}}
\newcommand{\tauburst}{\tau_{\rm burst}}
\newcommand{\DeltaM}{\Delta M}
\newcommand{\fM}{f_M}
\newcommand{\AFUV}{{A_{\rm FUV}}}
\newcommand{\LFUV}{{L_{\rm FUV}}}
\newcommand{\boldtheta}{{\theta}}
\newcommand{\bx}{\mathbf{x}}
\newcommand{\bz}{\mathbf{z}}
\newcommand{\R}{\mathbb{R}}

\newcommand{\affQMUL}{1}
\newcommand{\affMPIA}{2}
\newcommand{\affESO}{3}
\newcommand{\affCfA}{4}
\newcommand{\affCarnegie}{5}
\newcommand{\affLeiden}{6}
\newcommand{\affAmsterdam}{7}
\newcommand{\affHawaii}{8}

\defcitealias{Goodman_Rafikov_2001}{GR01}

\begin{document}

%%%%%%%%%%%%%%%%%%%%%%%%%%%%%%%%%%%%%%%%
% if you use custom commands in your title,
% ensure to check your title when submitting!
%%%%%%%%%%%%%%%%%%%%%%%%%%%%%%%%%%%%%%%%
   %%%%%%%%%%%%%%%%%%%%%%%%%%%%%%%%%%%%%%%%%%%%%%%%%%

%%%%%%%%%%%%%%%%%%% TITLE PAGE %%%%%%%%%%%%%%%%%%%

% Title of the paper, and the short title which is used in the headers.
% Keep the title short and informative.
\title{Solving the Herbig lifetime problem with replenishment and suppressed mm-continuum emission} 

\titlerunning{Recycled Herbig discs}
\authorrunning{A. J. Winter et al.}

% The list of authors, and the short list which is used in the headers.
% If you need two or more lines of authors, add an extra line using \newauthor
\author{
Andrew J. Winter\inst{\affQMUL}\corrauth{andrew.winter@qmul.ac.uk}
\and Lucas M. Stapper\inst{\affMPIA}
\and Miguel Vioque\inst{\affESO}
\and Myriam Benisty\inst{\affMPIA}
\and Alice S. Booth\inst{\affCfA}
\and Sierra L. Grant\inst{\affCarnegie}
\and Michiel R. Hogerheijde\inst{\affLeiden,\affAmsterdam}
\and \'Alvaro Ribas\inst{\affQMUL}
\and Jonathan P. Williams\inst{\affHawaii}
\and David J. Wilner\inst{\affCfA}
}

\institute{
Astronomy Unit, School of Physics and Astronomy, Queen Mary University of London, London E1 4NS, UK
\and Max Planck Institute for Astronomy, Heidelberg, Germany
\and European Southern Observatory, Karl-Schwarzschild-Stra{\ss}e 2, Garching bei M\"unchen, Germany
\and Center for Astrophysics $\vert$ Harvard \& Smithsonian, Cambridge, MA, USA
\and Carnegie Institution for Science, Earth and Planets Laboratory, Washington, DC, USA
\and Leiden Observatory, Leiden University, The Netherlands
\and Anton Pannekoek Institute for Astronomy, University of Amsterdam, The Netherlands
\and Institute for Astronomy, University of Hawai'i, Honolulu, HI, USA
}

% Abstract of the paper
\abstract{
{A recent census of discs around nearby Herbig stars has offered great opportunity for modelling, and a puzzling lifetime problem; not just for individual outliers, but for the Herbig population as a whole. Here we consider what is required to reconcile the apparent high accretion rates and low dust masses around the stars of mass $1.5-4\,M_\odot$ that continue hosting discs for $\sim 4$~Myr.}
{We develop simple extensions of the canonical magnetohydrodynamic (MHD) wind and viscously driven disc evolution models to emulate accretion bursts, increasing accretion rates with age and replenishment of the disc from the interstellar medium (ISM).
We fit the observed population using a surrogate convolutional neural network model (CNN) coupled with nested sampling, which allows us to fully explore the complex parameter space.}
{Neither MHD wind nor viscous models can reproduce the inferred system properties. Variable accretion models require extremely high initial disc masses and predict high-mass, low-accretion-rate
systems that are not present in the observed sample.
Instead, we find {that both late-stage infall at a rate $\sim 10^{-7}\, M_\odot$~yr$^{-1}$ over Myr time-scales and lower mm-continuum fluxes than canonically expected ($10^{-2}$ dust-to-gas ratio) are required to solve the lifetime problem.}}
{ We review the limitations of our approach and discuss alternative solutions, \chg{including systemic errors in observed accretion rates}. Whatever the solution may be it is clear that the Herbig lifetime problem is an important challenge for the field of planet formation.}

}

   \maketitle
\nolinenumbers

%%%%%%%%%%%%%%%%%%%%%%%%%%%%%%%%%%%%%%%%%%%%%%%%%%

%%%%%%%%%%%%%%%%% BODY OF PAPER %%%%%%%%%%%%%%%%%%

\section{Introduction}

Herbig Ae/Be stars are young, optically visible, intermediate-mass  stars that occupy 
the regime between low-mass T Tauri stars and the progenitors of high-mass stars \citep{Herbig_1960,Waters_ea_1998,Brittain_ea_2023}. 
\citet{Herbig_1960} defined A- and B-type emission-line stars associated with obscured regions and nearby nebulosity. 
In modern usage, the definition is broader and usually refers to young intermediate-mass stars showing evidence of accretion signatures and/or infrared excess, with typical masses of roughly \(1.5\)--\({12}\,M_\odot\) 
\citep{The_ea_1994,Vioque_ea_2018,Wichittanakom_ea_2020}. 
Herbig stars  commonly exhibit strong and variable emission lines, especially H\(\alpha\), tracing active circumstellar gas, accretion, and winds, while their spectral energy distributions show near- and mid-infrared excesses that reveal hot inner dust and cooler outer disc material \citep{Waters_ea_1998,Mendigutia_2020, Brittain_ea_2023}. Interferometric and high-angular-resolution imaging studies have demonstrated that many Herbig stars host gaseous and dusty discs, often with inner cavities or rims near the dust sublimation radius \citep{Lazareff_ea_2017, Marcos-Arenal_ea_2021}, and in some cases with evidence for ongoing planet-disc interaction \citep{Garufi_ea_2017,Garufi_ea_2018,Stapper_ea_2022, Brittain_ea_2023}. {As the progenitors of planetary systems around stars with masses just above the solar-mass peak of the giant-exoplanet occurrence rate \citep{Johnson_ea_2010,Fulton_ea_2021}, Herbig stars are important laboratories for studying how accretion, disc evolution, and planet formation change with stellar mass \citep{stapper_ea_2026}.}

However, evidence is growing for a tension in the demographics of Herbig discs. 
\citet{Grant_ea_2023} first highlighted the `Herbig lifetime problem', finding that Herbig discs with the lowest dust masses have 
very short inferred accretion time-scales. 
This has been further emphasised by the recent sample presented by \citet{stapper_ea_2026}, 
which extends this same tension to a much larger, more homogeneously characterised sample {(243 Herbig stars in total)}.
Many systems in this sample exhibit extremely short instantaneous accretion time-scales, 
$M_{\rm disc}/\dot{M}_{\rm acc}$, in some cases below $10^{4}$~yr, implying that their discs would 
be rapidly exhausted if the currently inferred accretion rates were sustained. 
On the other hand, the observed number of Herbig stars in the local volume, when compared with the 
local star-formation rate \citep{Quintana_ea_2025}, suggests disc lifetimes of several Myr for the 
lower-mass Herbig population. This estimate is broadly consistent with the relatively old ages inferred 
from HR-diagram fitting. If the accretion rates are not systematically and severely overestimated, 
these two independent lines of evidence together imply a lifetime problem: the discs appear to be 
accreting too rapidly to survive for the durations implied by their demographics and stellar ages.

Here we investigate possible physical resolutions to this lifetime problem. Our aim is to explore the feasibility of some of the most likely possibilities, which include:
\begin{enumerate}
    \item \textit{Variable accretion rates:} The apparently short accretion timescales may be transient due to a short period of elevated accretion. This may be due to globally increasing angular momentum transport efficiency at late times, or due to accretion bursts driven by cyclic instabilities \citep{Bell_Lin_1994, Armitage_ea_2001, DAngelo_ea_2010}. One variant of variable accretion proposed by \citet{Brittain_ea_2026} is the late-time acceleration 
    of accretion rate as stars contract onto the main sequence. The rising effective temperature drives an higher far-ultraviolet (FUV) field, photoionising the disc surface layer and thereby accelerating wind- or MRI-driven accretion \citep{Perez-Becker_Chiang_2011, Bai_Stone_2013}.
    \item \textit{Continuum flux suppression:} We infer a short accretion time-scale by assuming that the disc mass can be estimated by the continuum flux, which depends both on opacity and the dust-to-gas ratio. If discs are substantially more massive than their continuum flux would imply, their lifetimes would be correspondingly longer. One physical reason may be rapid inward drift of large dust grains due to inefficient trapping \citep{Weidenschilling_1977, Birnstiel_ea_2012}. 
    \citet{Grant_ea_2023} noted that the short-lifetime objects in their sample were preferentially compact and unresolved, lacking the substructure seen in many other Herbig discs, with lower infrared excess (Meeus Group~II, \citealt{Meeus_ea_2001}). These discs could therefore be dust-poor, or they could be unresolved, optically thick discs whose mass the millimetre flux severely underestimates \citep[e.g.][]{Ballering_ea_2019} .
    \item \textit{Extended late-stage infall:} One way to resolve the lifetime problem is if mass is continually added to the disc over its lifetime. This would mean that the instantaneously observed mass would not reflect the potential reservoir of material remaining to be accreted. In favour of this hypothesis, Herbigs were originally defined to have associated optical nebulosity \citep{Herbig_1960}{, though this aspect of the definition has been dropped for modern Herbig studies.} Both recent observational \citep[e.g.][]{Huang_ea_2023, Speedie_ea_2025} and theoretical \citep{Padoan_ea_2014,Kuffmeier_ea_2023, Winter_ea_2024a} studies have argued in favour of late-stage infall from the ISM continuing for Myr for at least some discs.
\end{enumerate}

In this work, we explore combinations of these three solutions. The most obvious way to do this would be forward modelling and likelihood maximisation. However, even in 1D, modelling of this kind faces two fundamental problems. The first is computational expense; traditional parameter space exploration needs $\gtrsim 10^4$ likelihood evaluations, while reliably comparing populations for each parameter set would require sampling $\sim 10^{4}$ individual disc integrations. The second problem is that the models themselves are under-constrained by the data. Regarding the latter, biased sampling and uncertainty in stellar ages in individual star forming regions pose a serious problem to modelling efforts. On a population level, we are also limited to relatively few measurement quantities (typically continuum flux, accretion luminosity and infrared excess). When compared to the large number (tens) of potentially variable parameters, severe degeneracies and complex likelihood planes are inevitable.  Historically, efforts in the direction of disc population modelling have therefore been restricted to an ad-hoc `educated guess' both for observed age distributions and parameter selection to reduce dimensionality and exploration range. 

We tackle some of these issues by applying a simplified set of analytic model families to a new sample of Herbig discs \citep{stapper_ea_2026}. This dataset contains a nearly volume complete sub-sample within $\sim 500$~pc, which can therefore be assumed to be drawn from a parent sample of intermediate mass stars with a uniform age distribution, since it samples numerous different star forming regions. This immediately allows us to overcome sampling problems and age uncertainties: we do not need to assume individual stellar ages. In terms of modelling, the spirit of our procedure is to build models that are flexible, simple and inexpensive for which plausible parameter ranges can be identified. This approach allows us to estimate what conditions would be required to reconcile the observed disc masses, accretion rates, and inferred lifetimes. By comparing these simple models with the observed properties of the sample, we assess whether various mechanisms can plausibly account for the apparent mismatch between short accretion time-scales and long disc lifetimes.

In the following manuscript, Section~\ref{sec:sample_description} describes the observational sample and constraints by which we measure the success of our model. Section~\ref{sec:modelling}
is a description of our models and likelihood maximisation procedure. Section~\ref{sec:results} \chg{presents and discusses our results, including the caveats of our approach and possible observational tests, and Section~\ref{sec:conclusions} summarises our conclusions.}

\section{Observational sample}
\label{sec:sample_description}

We base our target list on the unified Herbig-star catalogue presented by \citet{stapper_ea_2026}, who compile spectroscopically confirmed Herbig stars with Gaia DR3 information and distances consistent with $d < 1$ kpc with millimetre continuum constraints from ALMA/ACA, SMA, and NOEMA. Their parent sample is drawn from the recent Herbig-star literature and is an exhaustive literature census. 
Although it is not volume complete inside $1$~kpc, it is close to complete inside $\sim 300$~pc.
Starting from 258 candidate Herbig stars, \citet{stapper_ea_2026} homogenise the stellar parameters by compiling effective temperatures and luminosities from the literature, 
inferring stellar masses, radii, and ages from comparison with PARSEC evolutionary tracks \citep{Nguyen_ea_2022}, using effective temperatures and luminosities compiled from \citet{Vioque_ea_2018, Wichittanakom_ea_2020, GuzmanDiaz_ea_2021, Valegard_ea_2021, Vioque_ea_2022} and \textit{Gaia} DR3 geometric distances \citep{BailerJones_ea_2021}.

They also assemble mass accretion rates from the literature: roughly one third are derived from UV-excess/Balmer-jump measurements \citep{Fairlamb_ea_2015, Manara_ea_2023}, with the remaining two thirds derived from emission-line diagnostics, primarily H$\alpha$ \citep{Wichittanakom_ea_2020, Vioque_ea_2022}. All rates are homogenised to a common disc truncation-radius assumption \citep{Mendigutia_ea_2011}. {We note that the line-based rates are themselves typically calibrated against the UV-excess measurements \citep{Mendigutia_ea_2011}, and can additionally be contaminated by winds rather than accretion alone \citep[e.g.][]{Kraus_ea_2008}, so the two sets of accretion-rate estimates are not fully independent.}
Dust disc masses are derived from new and archival ALMA/ACA, SMA, and NOEMA millimetre continuum fluxes \citep{Stapper_ea_2022, Stapper_ea_2024, Stapper_ea_2025a, Stapper_ea_2025b}, converted to a dust mass via the standard optically-thin scaling relation \citep{Hildebrand_1983} 
with a fixed dust opacity \citep{Beckwith_ea_1990} and a luminosity-dependent dust temperature \citep{Andrews_ea_2013} appropriate to the higher luminosities of Herbig stars relative to T~Tauri stars.
 After excluding objects that fall outside the pre-main-sequence regime or have stellar masses below $1.5\,M_\odot$, their final catalogue contains 243 Herbig stars

In this work, we further restrict the sample to Herbig stars with stellar masses in the range $1.5 \leq M_\ast/M_\odot \leq 4$ within $500$~pc. This choice provides a relatively homogeneous, almost volume complete intermediate-mass sample that still includes many stars in the Orion star forming complex. It also avoids the more massive Herbig Be stars, for which the accretion mechanism may not be magnetospheric. An upper cutoff around $4\,M_\odot$ is motivated by \citet{Wichittanakom_ea_2020}, \citet{Grant_ea_2022}, \citet{Mendigutia_2020} and \citet{Vioque_ea_2022} and references therein, who find evidence that the accretion diagnostics of Herbig stars above this mass become increasingly inconsistent with the magnetospheric accretion picture that holds at lower masses. We further include only those stars with measured or upper-limit accretion rates, since a lack of accretion rate measurement cannot be statistically interpreted within this sample. This leaves 93 stars for statistical comparison with models. The initial mass function (IMF) weighted average lifetime in this range according to the results of \citet{stapper_ea_2026} is $4.2^{+0.79}_{-0.66}$~Myr, which we will use for the likelihood on disc survival times for our models.

\section{Modelling procedure}

\label{sec:modelling}

\subsection{Motivation}
\label{sec:motivation}
One-dimensional disc evolution models and associated similarity solutions have been used to reproduce population trends by several authors \citep{Clarke_2001, Rosotti_ea_2017, Alexander_ea_2023, Somigliana_ea_2023,  Anania_ea_2025, Malanga_ea_2025, Weder_ea_2026}. Recently, this has often achieved by drawing initial disc conditions from parameter space distributions, and comparing the outcome to observations quantitively or qualitatively. \chg{Particularly relevant in the present context is the recent work of \citet{Malanga_ea_2026}, who showed that discs around T Tauri stars in Lupus suffer their own lifetime problem, although this may be less extreme than for discs around the Herbigs.} In this work, we will investigate the role of stochastic replenishment histories on disc populations, introducing randomness not just between discs but for the history of each individual disc. 

There are several problems with applying similar approaches to previous works in our current context. Primarily, the observational data set contains several discs which are at high degrees of tension with (nearly) all parameter variants in some model families. This means that any likelihood function we apply may be very steeply dependent on the wings of our model observable distributions. When combined with strong model stochasticity, this is a serious problem for any traditional parameter space exploration, where it manifests as an extremely noisy likelihood function. Gradient descent or nested sampling algorithms will struggle to converge in this case, and may be biased by the stochasticity of the model. Smoothing with a kernel density estimate is not appropriate in this context, as the likelihood is dominated by the tails of the distribution, which will depend strongly on the adopted kernel and bandwidth and a small number of samples.

For this reason, we adopt the following procedure. First, to address the requirement of a large number of individual disc calculations, we apply simplified analytic solutions to disc evolution that can be solved piecewise for discrete replenishment events or accretion bursts (described in Section~\ref{sec:model_fams}). This allows us to generate a large number of models for each parameter at low computational expense. However, after experimentation this was still not sufficient to address {the issue of the strong stochasticity of model disagreement dependent on sampling a small number of points, as discussed above}. 
To tackle this problem, we train a surrogate neural network to predict the lifetimes and observable distributions in dust mass and accretion rate space (Section~\ref{sec:surrogate_CNN}). 
This produces a smooth, deterministic likelihood function that can be explored with nested sampling, allowing us to identify best-fitting models and parameter ranges (Section~\ref{sec:parameter_space}). This allows us to identify best-fitting models, distinguish between model families based on evidence, and conclude what range of parameters are required to explain the observations.

\subsection{Model families}
\label{sec:model_fams}

We adopt seven different model families to test against our observed population of Herbig systems. These are :
\begin{itemize}
    \item \textit{Viscous with photoevaporation (\texttt{VISC}):}   Pure viscous disc evolution following well-known analytic models \citep{Lynden-Bell_Pringle_1974, Tabone_ea_2022}, with the addition of a constant wind due to photoevaporation \citep{Clarke_2001,Alexander_ea_2006, Owen_ea_2010, Sellek_ea_2024}. The latter is effectively just a constant-rate mass sink that could account for any non-accreted disc mass-loss.
    \item \textit{MHD wind (\texttt{MHD}):} Discs for which angular momentum is redistributed only due to magnetrohydrodynamic winds, which extract angular momentum and result in contraction \citep{Tabone_ea_2022}. 
    \item \textit{Viscous with photoevaporation and accretion bursts (\texttt{VISC-BURST}):} We model accretion bursts as a non-homogeneous Poisson process. We implement stochastic removal of disc mass by resetting the disc clock to the older age it would have had for the resulting lower mass. We then consider this fraction of the disc mass to accrete onto the star over a short time-scale $\tau_\mathrm{burst}$.
    \item \textit{MHD wind with accretion bursts (\texttt{MHD-BURST}):} Similar to the MHD wind case, but including bursting periods where the evolution time-scale is effectively shortened over a time-scale $\tau_\mathrm{burst}$. The decrease is set by an amplitude which is stochastic, and determines how much mass is removed in a given burst. In this case, for mathematical convenience, we make the simplification that the effective wind $\alpha$ is independent of the surface density ($\omega=0$). 
    \item \textit{Viscous with replenishment (\texttt{VISC-REP}):} We add mass to the disc in a similar stochastic way as for the viscous accretion burst models: discrete injections at times drawn from a non-homogeneous Poisson process. The disc clock is reset to an earlier time where it would have had the new total mass, then continues to evolve as it would have done from this time.
    \item \textit{MHD with replenishment (\texttt{MHD-REP}):} Similarly to the viscous case with replenishment, the disc clock is set by this replenishment. Unlike the MHD bursting case, here we are not required to make the simplifying assumption $\omega=0$.
    \item \textit{FUV-accelerated viscous accretion (\texttt{BRITTAIN}):} Following \citet{Brittain_ea_2026}, we consider a viscous model where the accretion rate accelerates as the FUV luminosity of the star increases. 
    We fit the amplitude of this increase as a free parameter, always proportional to the square root of the FUV luminosity $L_\mathrm{FUV}$.
    For the latter, we sample from the initial mass function \citep{Kroupa_2001}, for each mass and age adopting the \citet{Siess_ea_2000} evolutionary tracks and \citet{Coelho_2014} atmosphere models. 
    We note that, when comparing models to data, we do not distinguish between intermediate mass T Tauri stars (IMTTS) and Herbig stars as \citet{Brittain_ea_2026} do. 
    Both are included in the \citet{stapper_ea_2026} sample.
\end{itemize}
\chg{For the replenishment models, the choice of resetting a `disc clock' means that the scale radius, while implicit, is also effectively reset; for example, for the viscous model this means that the disc is kept compact by replenishment. The physical justification for this assumption (Appendix~\ref{section:viscrep_models}) and the mathematical description of these models more generally is described in greater detail in} Appendix~\ref{app:model_families}. The parameters are listed in Table~\ref{tab:params}, with definitions in Table~\ref{tab:param_defs}. Each model has a `non dust-depleted' and `dust depleted' version, the former being where we assume a canonical dust-to-gas ratio $10^{-2}$ \citep[with relevant assumptions of][in converting to dust mass]{stapper_ea_2026}, and the latter being where the dust mass inferred from mm-continuum flux is reduced by a factor drawn from a distribution (see Appendix~\ref{app:model_families}).

\subsection{CNN Surrogate}
\label{sec:surrogate_CNN}
We have seven different families of models, described by various parameters as summarised in Table~\ref{tab:param_defs}. We aim to compare the disc properties in the $\dot{M}_* - M_\mathrm{dust}$ plane and lifetimes for different sets of parameters across each of the models, and in doing so establish which model family best reproduces the observational data. However, as discussed in Section~\ref{sec:motivation}, this approach is not possible directly in our context. We need to define a smooth likelihood function, which does not change stochastically with random number generation. We can both achieve this and ensure our parameter space search is global by training a neural network to predict the properties of a disc population from a given set of input parameters. We describe the procedure and validation of our surrogate model in Appendix~\ref{app:CNN}. The surrogate is trained to predict the distribution of surviving discs in the plane $\dot{M}_* - M$, where $M$ is the gas mass, as well as the mean disc lifetime. 

In Appendix~\ref{app:CNN} we discuss the performance our surrogate model. We also demonstrate \textit{a posteriori} that our CNN surrogate performs sufficiently well that the maximum likelihood solutions are well distinguished between models with respect to the direct calculation after our parameter space exploration (see Section~\ref{sec:parameter_space}). 

\begin{table}
\centering
\small
\caption{Free parameters per model.  The four common parameters
($\langle \log  M_0 \rangle$, $\sigma_{M,0}$,
$\langle \log \tev\rangle$, $\sigma_{\tev}$)
are present in every model. There is a dust depeleted version of every model.}
\label{tab:params}
\setlength{\tabcolsep}{5pt}
\begin{tabular}{llc}
\toprule
Model & Additional free parameters & Total \\
\midrule
 Viscous & $\dot{M}_{\rm wind}$ & 5 \\
 MHD & $\fM$, $\omega$ & 6 \\
 Viscous bursting & $\dot{M}_{\rm wind}$, $\tauref$, $\tausf$, $\langle \log \DeltaM_0\rangle$,  & 10 \\
 & $\sigma_{\DeltaM}$, $\tauburst$ & \\
 MHD bursting & $\fM$, $\tauref$, $\tausf$, $\langle \log \DeltaM_0\rangle$, & 10 \\
 & $\sigma_{\DeltaM}$, $\tauburst$ & \\
 Replenished viscous & $\dot{M}_{\rm wind}$, $\tauref$, $\tausf$, $\langle\log \DeltaM_0\rangle$, $\sigma_{\DeltaM}$& 9 \\
 Replenished MHD & $\fM$, \chg{$\omega$,} $\tauref$, $\tausf$,  $\langle \log \DeltaM_0\rangle$, $\sigma_{\DeltaM}$ & {10} \\
 FUV-accelerated & $\langle\log\AFUV\rangle$, $\sigma_{\rm FUV}$ & 6 \\
 Dust depleted & $\sigma_\mathrm{\delta}$ & +1 \\
\bottomrule
\end{tabular}
\end{table}

\subsection{Parameter space exploration}
\label{sec:parameter_space}
Our full parameter space exploration technique is described in detail in Appendix~\ref{app:exploration}. 
For each model, we use our CNN surrogate model to estimate a mean lifetime and two-dimensional probability distribution of $(\log M_{\rm dust}, \log \dot{M}_{\rm acc})$ points. 
The latter is smoothed for each data point by the appropriate uncertainty. 
In the case of the dust depletion models, we apply a weighted convolution to shift the simulated probability density function by the appropriate amount. 
Since there are a small number of points that can have an outsized impact on the likelihood, we exclude the single worst fitting point from the likelihood evaluation for each parameter set.
A second term imposes the disc-lifetime prior obtained by \citet{stapper_ea_2026}.
We perform a nested sampling parameter space exploration with uniform prior over the same parameter ranges over which we trained the surrogate model. 
We validate the surrogate best-fit models a posteriori in Appendix~\ref{app:bestfit-surrogate}\chg{; the posterior distributions and MAP parameters of all models are given in Appendix~\ref{app:posteriors}}.

\section{Results and discussion}
\label{sec:results}
\begin{figure*}
    \centering
    \includegraphics[width=0.85\textwidth]{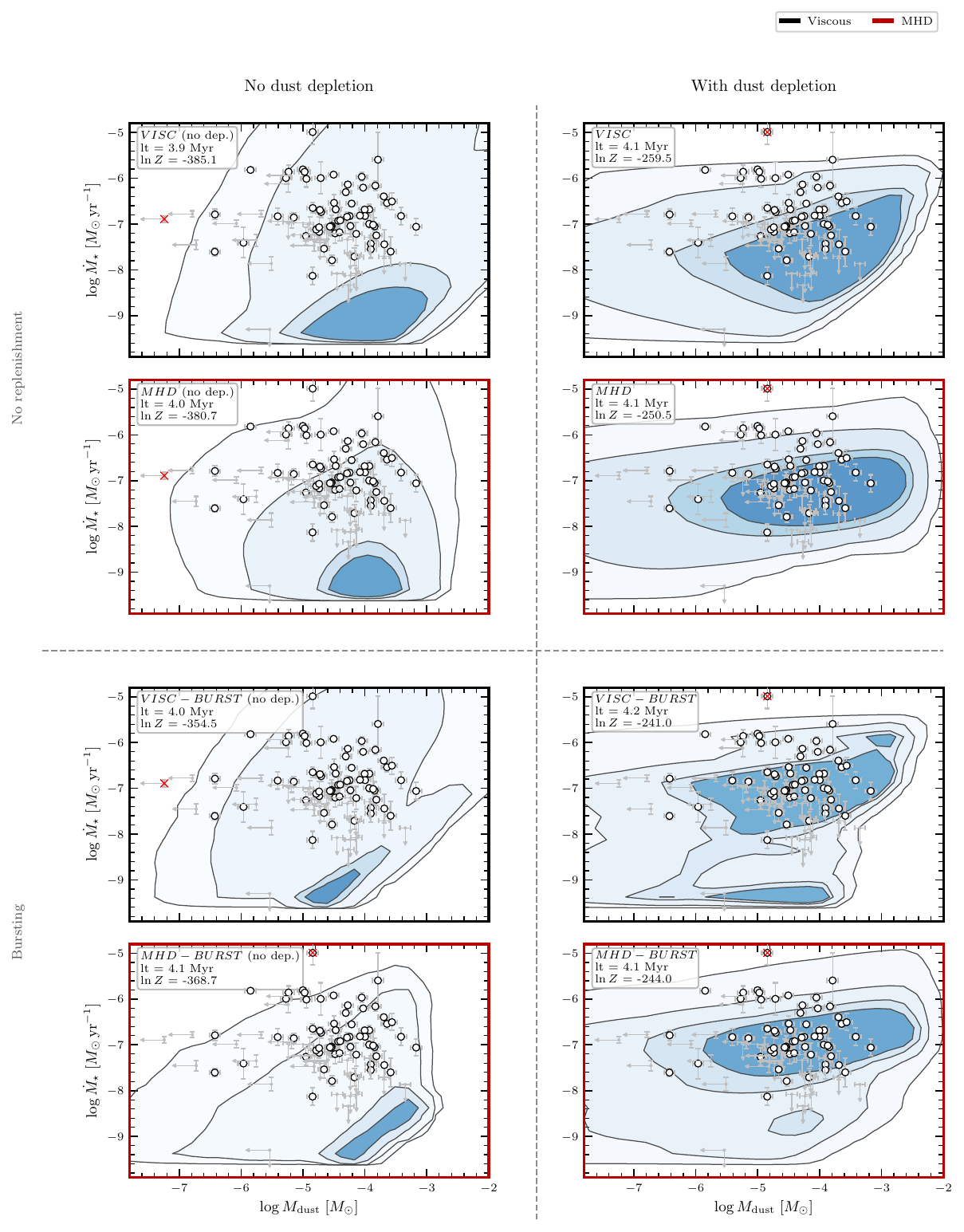}
    \caption{The best fitting model from each model family as identified via our nested sampling parameter space exploration. The points represent the observational data; the source dropped by that panel's leave-worst-point-out likelihood (Section~\ref{sec:parameter_space}) is marked with a red cross. Each panel shows the predicted distribution of dust mass and stellar accretion rate for a given model at its maximum-a-posteriori (MAP) parameters, obtained from nested-sampling fits to the observed Herbig sample. Filled contours show highest-density regions (HDR) of the models in blue, enclosing $50$, $68.3$, $95.4$ and $99.7$~percent of the population. Columns compare fits without (left) and with (right) dust depletion as a free parameter; rows show the viscous (black spine) and MHD (red spine) variants of each physical scenario. \chg{(Figure is continued overleaf)}}
    \label{fig:best_fit_model}
\end{figure*}

\begin{figure*}
    \ContinuedFloat
    \centering
    \includegraphics[width=0.85\textwidth]{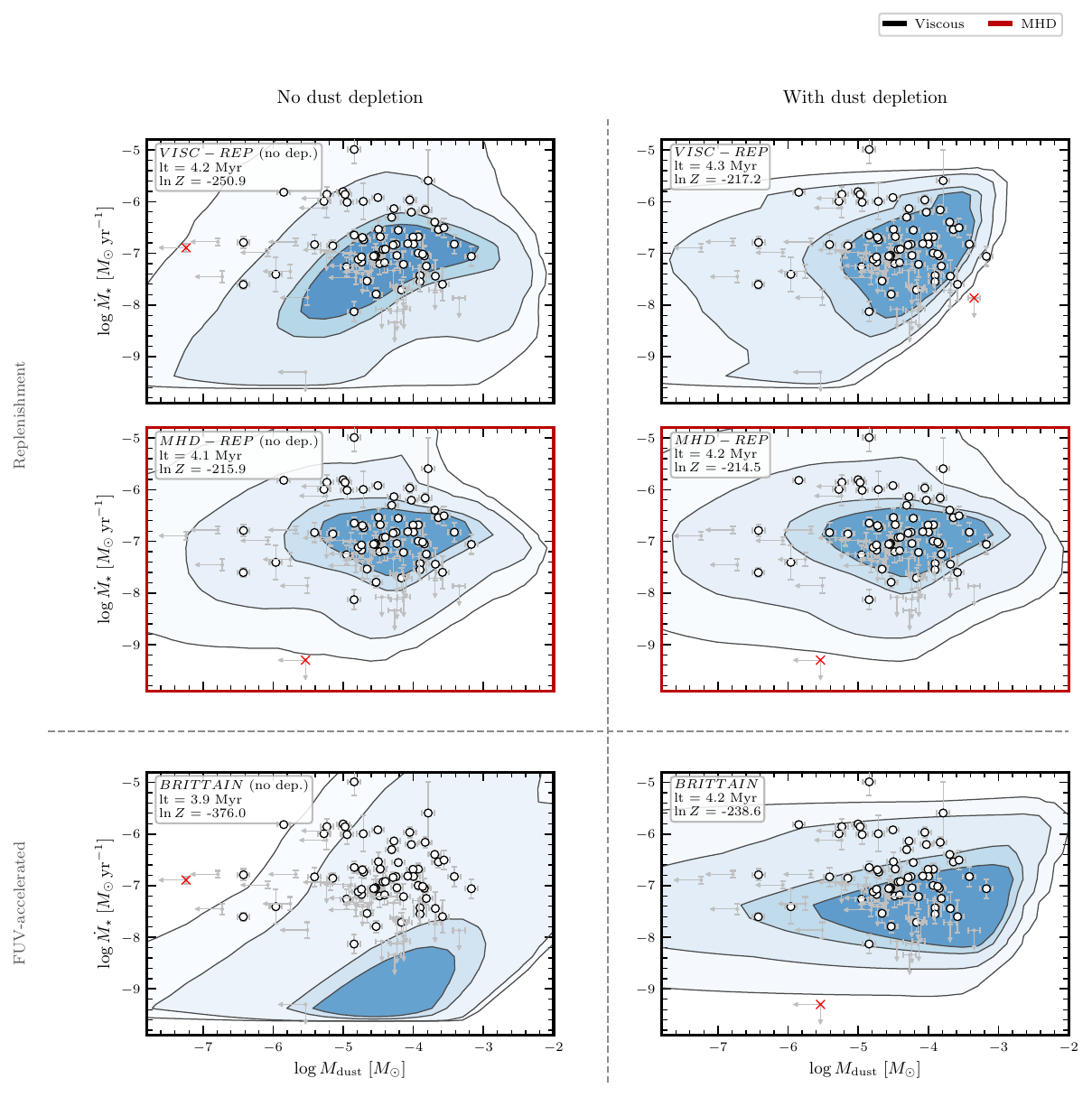}
    \caption[]{\chg{(Continued.) The replenished (\texttt{VISC-REP}, \texttt{MHD-REP}) and FUV-accelerated (\texttt{BRITTAIN}) models, shown as in the first part of the figure.}}
\end{figure*}

\begin{figure}
    \centering
    \includegraphics[width=\linewidth]{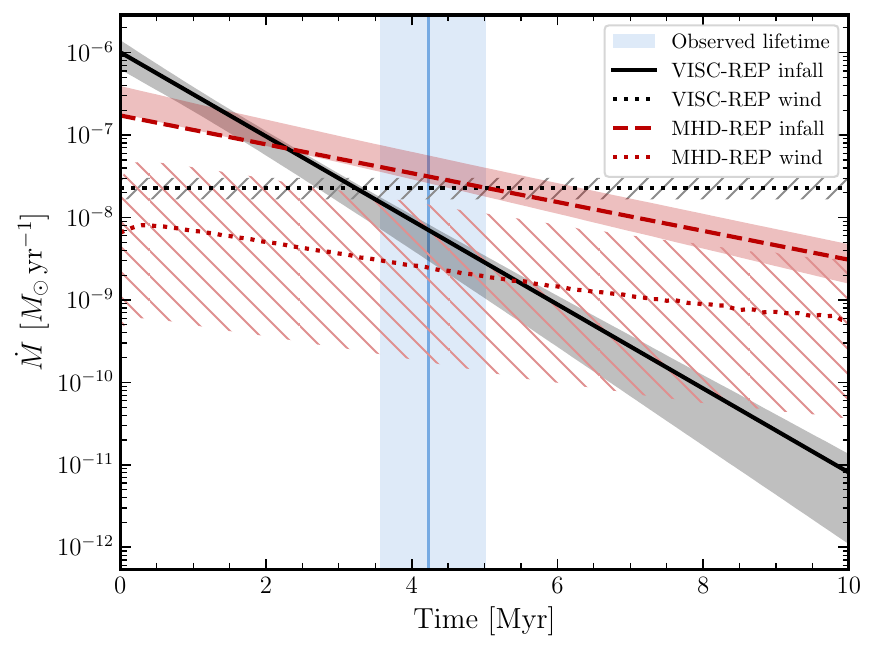}
    \caption{ Median mass-infall rate from stochastic replenishment events for the two best-fitting replenished models with dust depletion: \texttt{VISC-REP} (black, solid) and \texttt{MHD-REP} (red, dashed). Solid/dashed
    lines show the rate evaluated at each model's maximum-a-posteriori
    (MAP) parameters. Shaded bands show the 16--84th percentile
    posterior range. \chg{Dotted lines show the wind mass-loss rates at the MAP, with 16--84th percentile posterior ranges hatched. For \texttt{VISC-REP} this is $\dot{M}_{\rm wind}$, constant in time ($2.3\times10^{-8}\,M_\odot$~yr$^{-1}$). For \texttt{MHD-REP} the wind mass-loss is $f_M\,\dot{M}_*$, so we show the median over surviving discs ($\dot{M}_*>10^{-9.5}\,M_\odot$~yr$^{-1}$). The blue band shows the observed mean disc lifetime constraint (Section~\ref{sec:sample_description}).}}
    \label{fig:infall_rate}
\end{figure}

Our results are summarised by Figure~\ref{fig:best_fit_model}. 
\chg{Based on the statistically defined evidence, }the most favoured models are \texttt{MHD-REP} and \texttt{VISC-REP} with dust depletion \chg{($\ln Z = -214.5$ and $-217.2$, respectively) and \texttt{MHD-REP} without dust depletion ($\ln Z = -215.9$), which are close to one another relative to the spread across all seven families (Appendix~\ref{app:bestfit-surrogate}\chg{, Table~\ref{tab:evidence}}), and in the context of possible hidden systemic uncertainties (Section~\ref{sec:caveats}).} In fact, we favour the viscous model for  the reasons discussed in Section~\ref{sec:replenishment} and Appendix~\ref{app:bestfit-surrogate}:  
\texttt{VISC-REP} requires a more sensible replenishment rate, and can produce low accretors more easily.

\subsection{Reduced continuum flux}

 One of the clearest conclusions from our modelling procedure is that \chg{for all model families except \texttt{MHD-REP}} substantial reduction in mm-flux with respect to canonical assumptions with $10^{-2}$ dust-to-gas ratio is required in order to produce the observed distribution of mm-fluxes and accretion rate.
Although replenished models do a better job of producing the population and lifetime without dust depletion, \chg{the replenished viscous model} still \chg{does} not reproduce many of the lowest dust mass (mm-flux) Herbigs. 
\chg{This} population still requires typical dust depletion of a factor $\sim \chg{15}$ \chg{($\sigma_\delta = 1.19$; Table~\ref{table:MAP_values})} in order to reproduce the observed population. \chg{By contrast, the replenished MHD-wind model reproduces the population with little or no dust depletion. However, this is achieved via a model that requires high infall rates for what may be an unreasonably long period (see Section~\ref{sec:replenishment}).} 
Without constant replenishment, the non-dust-depleted accretion time-scales ($\chg{100 \Mdust / \dot{M}_*}$) in the observed sample are down to tens of years for some of the most stringent dust mass upper limits. For discs that typically survive several Myr, we only expect to observe such cases for one in $\sim 10^5$ Herbig discs, making them very difficult to explain without dust depletion. 

 Physical explanations for the required reduction of the mm-continuum flux fall into two categories: 
either there is less dust, or the optical properties of the dust in Herbig discs is unusual \citep[e.g.][]{Ma_2025}. 
Given the high accretion rates in several of these discs, these unusual dust properties may speculatively be related to high degrees of turbulence or strong magnetic fields in these discs. One physical possibility for inducing dust depletion is rapid radial drift of dust. \citet{Williams_ea_2024} argue that the observed radial extent of the mm-continuum emission across a population of discs can only be reconciled with disc gravitational stability if apparent gas-to-mm-flux ratios are broadly underestimated. In this scenario, much more massive, marginally gravitationally stable discs may rapidly produce planetesimals. The mm-continuum would then trace some minority products of the collisional cascade rather than the bulk of the solid mass \citep{Bernabo_ea_2022}.

We can ask whether observational evidence supports lower mm-continuum flux with respect to the gas mass than usually assumed. \citet{Stapper_ea_2024} used CO isotopologue emission to place constraints on the gas mass for a subset of our sample, {finding a moderately depleted mm-flux, and a lower inferred dust-to-gas ratio than ISM by a factor of a few for the population as a whole.} AB~Aur is a striking individual case, with a gas-to-dust ratio two orders of magnitude above the canonical value, and is notably undergoing rapid infall from the ISM, hinting at a link to replenishment \citep[see discussion below and][]{Speedie_ea_2024, Speedie_ea_2025}. Notwithstanding such examples, the depletion factors \chg{of $\sim 15$} required by \chg{the viscous} models {exceed the typical excess found by \citet{Stapper_ea_2024}.} In that context, \citet{Stapper_ea_2024} conclude that their gas-mass estimates do not resolve the short-accretion-timescale problem laid out by \citet{Grant_ea_2023}.

\subsection{Variable accretion models}
\label{sec:brittain_discussion}

The continuum depleted models with variable accretion rates (\texttt{VISC-BURST}, \texttt{MHD-BURST}, \texttt{BRITTAIN}) all have higher evidence than the non-variable models (although the \texttt{VISC-BURST} and \texttt{MHD-BURST} surrogate likelihoods may be somewhat optimistic, see discussion in Appendix~\ref{app:bestfit-surrogate}).
{All three} maximise the likelihood by finding solutions with extremely massive 
initial discs ($ M_0 \sim {0.25}$--${0.5} \, M_\odot$), {mostly} close to the edge of our prior range (Appendix~\ref{app:posteriors})
and highly suppressed mm-flux (factor {$\gtrsim 40$}).
This could be plausible, but models also predict 
a larger number of moderate accretion rates and high dust masses than are present in the 
data. This makes intuitive sense; the models achieve long survival times by retaining a population
of moderate accretors with high disc masses. 
We could further argue that the high dust masses are the result of our choice of functional 
form in depleting the mm-flux, which enforces that at least some discs have moderate depletion
factors. If all dust emission were reduced by a factor at least $\sim 10$, this would remove
these apparently high mass, moderate accretors from the model population. However, this would 
contradict evidence that the continuum-inferred gas-to-dust ratio in at least some massive Herbig discs is close to
the canonical ISM value \citep[e.g.][]{Stapper_ea_2024, Longarini_ea_2025}.

More generally, any scenario in which the accretion rate rises over the pre-main-sequence lifetime 
faces the same basic difficulty: 
our sample contains objects with implied instantaneous disc lifetimes of only $<1000$~yr, meaning we would have to have caught them at the very end of their evolution, 
just before disc dispersal. This is unlikely, and therefore variable accretion does not resolve
the Herbig lifetime problem.

%While the FUV-dependent accretion model (\texttt{BRITTAIN}) is a statistically better match to the data than the other variable accretion models,
%it still does not adequately explain the observed properties. This is because the evidence is highly sensitive to the lowest accretor, since the parameters the model favours 
%produce a hard lower limit on accretion due to the high weighting of the FUV-driven accretion channel  (which is constant for a fixed FUV luminosity). 
%In fact, this hard limit is not captured by the surrogate model, which permits a small-but-finite probability at low accretion rates 
%(see discussion in Appendix~\ref{app:bestfit-surrogate}).
%While this could be considered a problem with the surrogate model, zero probability of finding such low accretors would also be an arbitrary artefact of the model parameterisation. 
%This is an inherent ambiguity in modelling data where individual data points have a strong impact on likelihood evaulation,  but does not stop us from understanding the 
%key requirements of any successful model. Overall, we conclude that, if there are Herbig discs with accretion rates below $10^{-8.5}\, M_\odot$~yr$^{-1}$ and a significant fraction of

\subsection{Replenishment}
\label{sec:replenishment}

%The other clear conclusion is that disc replenishment is required to reproduce the observed population. Next to the replenishment models, the best models are the accretion bursting models with dust depletion. In these bursting models the majority of the synthetic disc population have apparent dust masses that are too large with respect to the observed population (the blue shaded region falls to the right of the points in the middle right two panels of Figure~\ref{fig:best_fit_model}). This is because the amount of dust depletion required to produce these discs in the bursting models would imply unrealistically large disc masses, close to or in excess of the stellar mass. The bursting models are not able to produce this peak because of the finite mass available in a sensible disc mass. This can be seen in Table~\ref{table:MAP_values}, where several of the burting model parameters are the edge of the prior space. For example, both models already require very high average initial disc masses $\sim 0.3 \, M_\odot$.  They also both require a typical dust depletion factor of $50$, and in the case of the viscous models a wind mass-loss $\sim 10^{-9} \, M_\odot$~yr$^{-1}$, which is probably low for super solar mass stars \citep[e.g.][]{Sellek_ea_2024}. 

Models with replenishment are clearly the best description of the data on a purely statistical level. The MAP parameters for these models are shown in Table~\ref{table:MAP_values}\chg{, and their full posterior distributions in Appendix~\ref{app:posteriors} (Figures~\ref{fig:corner_visc_replenished} and~\ref{fig:corner_mhd_replenished}).} We find that both of these models prefer almost continuous replenishment (small $\tau_\mathrm{rate,0}$). The averaged rate of infall for both the \texttt{MHD-REP} and \texttt{VISC-REP} models are shown in Figure~\ref{fig:infall_rate}, corresponding to
\begin{equation}
    \dot{M}_\mathrm{infall}(t) = \dot{M}_\mathrm{infall,0}\cdot  \exp (-t /\tau_\mathrm{infall}),
\end{equation}where \chg{$\tau_\mathrm{infall} = \tau_\mathrm{decay}/2$, since both the event rate and the median packet mass decline as $\exp(-t/\tau_\mathrm{decay})$.} For the MHD case we have $\dot{M}_{\rm infall,0} = \chg{1.7\times10^{-7}} \, M_\odot$~yr$^{-1}$ and $\tau_\mathrm{infall} = \chg{2.5}$~Myr, while for viscous models $\dot{M}_{\rm infall,0} = \chg{1.0\times10^{-6}} \, M_\odot$~yr$^{-1}$ and $\tau_\mathrm{infall} = \chg{0.85}$~Myr. Although the MHD case requires a lower initial rate, the epoch over which infall must be substantial is longer than for the viscous disc case. This is because our approach of `resetting' allows viscous discs a greater
relative increase in accretion rate than MHD discs for the same mass
injection. Sustaining the observed accretion
rates therefore requires a longer lasting supply of replenishment events in
the MHD case. \chg{Qualitatively, we argue that such a long epoch of replenishment may be physically difficult to sustain }

\chg{Figure~\ref{fig:infall_rate} shows how the viscous replenishment model is able to reproduce the data. Because its MAP viscous timescale is short ($t_{\rm ev} \approx 0.02$~Myr), the accretion rate is set by the replenishing supply of mass. For the first $\sim 3$~Myr, slightly less than the observed median disc lifetime, the infall rate exceeds the constant photoevaporative mass-loss rate ($\dot{M}_{\rm wind} \approx 2.3\times 10^{-8}\,M_\odot$~yr$^{-1}$), sustaining high accretion rates. Thereafter photoevaporation dominates and the discs are rapidly dispersed. The wind rate required is comparable to the lower edge of the observed accretion-rate distribution, and this is what reproduces the lack of observed discs at lower accretion rates (but see the discussion in Section~\ref{sec:caveats}). In \texttt{MHD-REP}, the wind mass loss is tied to accretion ($f_M\dot{M}_* \lesssim 10^{-8}\,M_\odot$~yr$^{-1}$) and remains below the infall rate throughout (with MAP $f_M\approx 0.03$). In this case, the disc survival timescale is set directly by the balance of replenishment with the stellar accretion rate.} Both models suggest that not only the disc, but the star may continue growing substantially over Myr time-scales. 

Circumstantial observational evidence for substantial late-stage infall include spectacular examples of late-stage infall \citep[e.g.][]{Huang_ea_2023, Speedie_ea_2025, Garufi_ea_2026, Galloway-Sprietsma_ea_2026}, the original definition of Herbigs as being associated with nebulosity \citep{Herbig_1960}, and high incidence of CO cloud contamination in interferometric data \citep{Stapper_ea_2024}. {Extended CO structures are also apparent around many Herbig stars the existing ACA data, but a dedicated analysis of this emission is left to future work.} However, present evidence remains qualitative on a population level.

We can also ask, physically how could such prolonged infall be sustained, and why might it operate preferentially on the lower mass ($1.5-4\,M_\odot$) Herbig stars \citep[][find higher mass Herbigs have shorter lifetimes]{stapper_ea_2026}? 
Young stellar groups undergo rapid two-body relaxation and mass segregation, kicking out lower mass members  \citep[e.g.][]{Bonnell_Davies_1998}. Higher mass members remain close to the
highest gravitational potential down which filamental structure may replenish ISM gas \citep[e.g.][]{Padoan_ea_2014}. 
While more massive stars produce ionising
radiation and winds, truncating any prolonged infall onto their own discs
\citep[e.g.][]{Dale_ea_2012}, $1.5$--$4\,M_\odot$ mass stars may occupy a Goldilocks zone for infall. {This is qualitatively consistent with \citet{Vioque_ea_2023}, who find that Herbig stars in this mass range remain as clustered as T~Tauri stars, whereas clustering declines for the more massive ($4$--$10\,M_\odot$) Herbig Be population.} Simulations without feedback have recovered high infall rates for the first $\sim 1$~Myr of the star's lifetime show that the stars continue to grow over this time, and this growth epoch is more extended for higher mass stars \citep{Kuffmeier_ea_2023}. Nonetheless, such a scenario is speculative and would probably depend strongly on conditions in a given environment.

This picture may be complicated by the dichotomy of Group I/II Herbig discs. The lowest dust-mass discs are typically Group~II \citep{Grant_ea_2023}, which have the shortest apparent lifetimes. However, the discs with evidence for large-scale infall or a surrounding envelope are mainly Group~I \citep[e.g. AB Aur --][]{diFolco_ea_2009}. One possibility is that Group~I evolves into Group~II after a period of infall, with dust rapidly drifting inwards. However, this scenario remains highly speculative. 

%\subsection{Consequences of the best-fit models}

%In order to focus the discussion, we will assume that all models that are not \texttt{VISC-REP} and \texttt{MHD-REP} with dust depletion are excluded. As discussed above, based on the available data this appears well justified -- although see caveats in Section~\ref{sec:caveats}. In this case, we can consider the required parameters to produce the best-fitting of the two model families, to explore what they would imply about Herbig disc evolution.  

\begin{table*}
\centering
\caption{Model parameters used in the model families and the prior sampling ranges.}
\label{tab:param_defs}
\small
\setlength{\tabcolsep}{4pt}
\begin{tabular}{p{2cm}p{5cm}p{4.2cm}p{2.0cm}p{2.8cm}}
\toprule
Parameter & Definition & Models & Initial sampling & Range \\
\midrule

\(\langle\log M_0\rangle\)
& Mean logarithmic initial gas mass of the population, where $M_0$ is normalised by $1\,M_\odot$
& All
& uniform in log
& \([-4.0,\,-0.3]\) \\

\(\sigma_{M,0}\)
& Logarithmic scatter in the initial gas-mass distribution
& All
& uniform
& \([0.05,\,1.5]\) \\

\(\langle\log\tev\rangle\)
& Mean logarithmic characteristic evolution timescale normalised by 1~Myr
& All
& uniform in log
& \([-2,\,1]\) \\

\(\sigma_{\tev}\)
& Inter-disc logarithmic scatter in the characteristic evolution timescale
& All
& uniform
& \([0,\,1.2]\) \\

\(\dot{M}_{\rm wind}\)
& External constant wind mass-loss rate
& \texttt{VISC}, \texttt{VISC-BURST}, \texttt{VISC-REP}
& log-uniform
& \([10^{-9},\,10^{-7}]\) \(M_\odot\,\mathrm{yr}^{-1}\) \\

\(f_M\)
& Global mass ejection-to-accretion ratio, \(f_M=\dot{M}_{\rm wind}/\dot{M}_*\)
& \texttt{MHD},  \texttt{MHD-BURST}, \texttt{MHD-REP}
& log-uniform
& \([10^{-3},\,50]\) \\

\(\omega\)
& Surface-density-dependent wind-torque exponent
& \texttt{MHD}, \texttt{MHD-REP} 
& uniform
& \([0,\,2]\) \\

\(\tauref\)
& Initial replenishment-event rate timescale
& \chg{\texttt{VISC-BURST}, \texttt{MHD-BURST},} \texttt{VISC-REP}, \texttt{MHD-REP}
& log-uniform
& \([10^{-2.5},\,5.0]\) Myr \\

\(\tausf\)
& Decay timescale of the replenishment-event rate and median packet mass
& \chg{\texttt{VISC-BURST}, \texttt{MHD-BURST},} \texttt{VISC-REP}, \texttt{MHD-REP}
& log-uniform
& \([0.5,\,5.0]\) Myr \\

\(\langle\log\Delta M_0\rangle\)
& Mean logarithmic initial replenishment or accretion burst packet mass, normalised by $1\, M_\odot$
& \texttt{VISC-BURST}, \texttt{MHD-BURST}, \texttt{VISC-REP}, \texttt{MHD-REP}
& uniform in log
& \([-3, -1]\) \\

\(\sigma_{\Delta M}\)
& Logarithmic scatter in replenishment or accretion burst packet masses
& \texttt{VISC-BURST}, \texttt{MHD-BURST}, \texttt{VISC-REP}, \texttt{MHD-REP}
& uniform
& \([0,\,1.5]\) \\

\(\tau_{\rm burst}\)
& {Timescale on which each burst drains onto the star}
& \texttt{VISC-BURST}, \texttt{MHD-BURST}
& log-uniform
& \([0.1,\,5.0]\) Myr \\

\(\langle\AFUV\rangle\)
& Median amplitude of the (lognormal, per-star) FUV-driven accretion channel, $\dot{M}_{\rm FUV}=\AFUV\,(\LFUV/L_\odot)^{1/2}$
& \texttt{BRITTAIN}
& log-uniform
& \([10^{-8},\,10^{-3}]\,M_\odot\,\mathrm{yr}^{-1}\) \\

\(\sigma_{\rm FUV}\)
& Log-space (dex) scatter of the per-star FUV amplitude $\AFUV$ about its median
& \texttt{BRITTAIN}
& uniform
& \([0,\,1.5]\) dex \\

\(\sigma_{\delta}\)
& Logarithmic scatter of the exponential dust-depletion distribution below the standard dust-to-gas ratio
& All
& uniform
& \([0,\,2.0]\) \\

\bottomrule
\end{tabular}
\end{table*}

\subsection{Caveats and tests}
\label{sec:caveats}
The above conclusions hold given the several explicit and implicit assumptions we have made. We summarise these assumptions here:
\begin{itemize}
    \item \textit{Accretion rate measurements:} We have assumed that the measurements of accretion rate are not systematically wrong. In particular, if the true accretion rates for these systems are much lower than has been reported, this may reduce the need for rapid replenishment. Having experimented with a systematic reduction applied uniformly to all accretion rates, a factor $\gtrsim 15$ would be required to reconcile the observations with models without suppressed mm-flux or mass replenishment. Such a large correction appears implausible: accretion rates derived from different diagnostics (e.g.\ the UV/Balmer-jump excess versus optical emission lines) are broadly consistent with one another for the subset of our sample where both are available \citep{Mendigutia_ea_2011}. {Emission-line diagnostics can, however, be contaminated by winds rather than accretion alone \citep[e.g.][]{Kraus_ea_2008}, and are calibrated against the UV-excess rates rather than fully independent of them, so a bias common to both cannot be excluded \citep{Mendigutia_ea_2015}.} \chg{Measured accretion rate and dust mass are also not significantly correlated, unlike for T Tauri stars \citep[e.g.][]{Grant_ea_2023}, perhaps hinting that the inferred accretion rates are probing a common source of contamination unrelated to stellar accretion. However, the inferred dust mass distributions are more anomalous with respect to an expectation from extrapolation of T Tauri star disc masses \citep{stapper_ea_2026}, so it is not clear systematic errors in the accretion rate measurements are responsible for this lack of correlation.}
    \item \textit{Herbig lifetimes:} The lifetimes of the Herbig discs are based on both H-R diagrams and counting the numbers of these Herbigs in comparison to the expected star formation rate. While these two estimates agree that Herbigs are not young, this agreement could be coincidental. H-R diagram fitting is notoriously challenging, while counts are based on a steady state assumption that may break down locally (see \citealt{stapper_ea_2026}).
    \item \textit{Completeness:} We have assumed a fairly high degree of completeness inside $\sim {500}$~pc based on the findings of \citet{stapper_ea_2026}. Great incompleteness would broadly make the lifetime problem more acute by increasing the true number of disc-hosting stars, requiring longer lifetimes. Therefore, even if these hypothetical missing discs all had low accretion rates, this would alter the dispersal parameters we infer (e.g. $\omega$, $\dot{M}_\mathrm{wind}$) but probably not our qualitative conclusions.
    \item \textit{Binarity:} Many (most) stars in the mass range $1.5-4\, M_\odot$ are binaries. We have neglected the influence of a binary companion on disc evolution in our models. We would expect binarity to be most important for an intermediate separation binaries $a \sim 1{-}40$~au \citep{Kraus_2012, Duchene_Kraus_2013, Zagaria_ea_2021, Panic_ea_2021}. Based on the results of \citet{Moe_diStefano_2017}, for A and late B stars a binary fraction of $\sim 20-30$~percent in this regime is reasonable (see Table 13 of that work). This is plausibly lower for disc-hosting stars, extrapolating from the results of T Tauri surveys \citep{Kraus_2012}. Since the modelling challenge is in producing the bulk of disc properties, even if 30~percent of discs in binaries were entirely focused in one region of accretion rate-flux space, this would not clearly resolve the problem we have laid out. Since such discs may live for a shorter time, this could then imply an even longer lifetime of the remaining discs around single stars. 
    \item \textit{Model parametrisation:} Clearly our models are highly simplified. However, our philosophy of flexibility and optimism  means that the tensions we have identified are real, leaving us confident of ruling out model families based on the available observational constraints. The one exception may be in the case of severely multi-modal distributions in various parameters, not captured by the continuous distributions we imposed. It is not clear what the origin of strong multi-modality would be, and particularly how it would improve the model fit to data in cases of such extreme disagreement. For well-fitting models however, we present parameters only as estimates of what is needed, and these would certainly change with the complexity of the model. If late-stage infall itself drives turbulence and accretion bursts \citep{Hales_2024, Winter_ea_2024c}, this would probably affect the required isolated evolution time-scale $t_\mathrm{ev}$. \chg{Our favoured model also assumes that mass that is added is immediately incorporated into a similarity profile, which effectively resets the disc's characteristic radius and keeps the accretion time-scale short. As discussed in Appendix~\ref{sec:reset_test}, we expect accreted material to have low angular momentum, and this simplifying assumption is the best that we can do in lieu of a more detailed calculation of where and how disc material is incorporated into the disc \citep[some efforts on this front are being made -- e.g.][but are yet to be incorporated into a statistical framework]{Ooyama_ea_2026, Yun_ea_2026}.}
\end{itemize}

While each individual point above appears unlikely to dramatically change our conclusions, a combination of several of these considerations may do so.  We therefore suggest the following observational tests for the future:
\begin{itemize}
    \item Multi-tracer accretion rate studies for the highest accretion rate Herbig stars is perhaps the most urgent test. This is because accretion rates appear to pose the greatest problem to explain. However, there is no clear dichotomy in accretion rates between different measurement methods in the existing sample. 
    \item Searching for molecular gas tracers among the lowest mm-flux sources would help establish if the dust-to-gas ratio is really anomalously low in these cases. Otherwise, it is difficult to explain the observed accretion rates, even with rapid replenishment.
    \item Searching for low levels of accretion among the young, intermediate stellar mass population that has not yet been designated as Herbigs would test whether the bulk of accretion time-scales for disc-hosting intermediate mass stars are really so short. However, new Herbigs would also imply longer lifetimes, so it is not clear that this would solve the Herbig lifetime problem. {An X-shooter survey along these lines by \citet{Iglesias_ea_2023} did not identify such a population.}
    \item Using dynamical stellar masses to better constrain ages of Herbig stars \citep[e.g.][]{Zallio_ea_2026}, to further test the lifetimes that were inferred by \citet{stapper_ea_2026}. While current H-R diagram fitting and counts of Herbig stars are currently in broad agreement, recent and nearby bursts of star formation could still alter the conclusion that discs around Herbig stars live on average $\sim 4$~Myr. To substantially change our conclusion, this would require a large ($\sim 100$) group of local A and B stars that have similar ages $\lesssim 4$~Myr, and which we would then expect to have a common origin.
    \item Searching for tracers of late-stage replenishment on $\sim 10^4$~au scales would test the hypothesis that Herbig replenishment is widespread. 
\end{itemize}

\section{Conclusions}
\label{sec:conclusions}

In this work, we utilised a recently compiled sample of Herbig star accretion rates and dust mass estimates that is nearly complete within $500$~pc to explore the consequences for disc evolution. 
We showed that neither MHD nor viscous disc evolution models are capable of explaining the inferred accretion rates, dust masses and lifetimes of the low mass Herbig stars (stellar mass $1.5-4\,M_\odot$).

Based on our simple models and thorough parameter space exploration, the only models capable of producing this population {are those in which} the Herbig discs are substantially replenished over several Myr\chg{. Replenished viscous discs additionally require the mm-continuum flux to be severely reduced (by a factor $\sim 15$ with respect to canonical estimates assuming $10^{-2}$ gas-to-dust ratio), whereas replenished MHD-wind discs require little depletion of the mm-flux but a very extended period of replenishment. It is for the latter reason that we favour the viscous replenished models as more physically plausible. However, this conclusion might depend on our modelling assumptions, particularly how fresh material is redistributed through an existing disc (see Appendix~\ref{section:viscrep_models}). Understanding this distribution of material is a goal for future work.}

We discussed some physical scenarios by which \chg{rapid late-stage replenishment of Herbig discs may be possible,} as well as the potential for systematic errors in the inferred population properties that could resolve the lifetime problem.  \chg{Finally, we discussed the observational tests which are required to test the possible solutions, including: multi-tracer accretion rate studies, molecular gas disc mass estimation for low mm-flux sources and the hunt for signatures of late-stage replenishment of the discs.  }

Evidently, the discs around Herbig stars represent both an intriguing puzzle and a rich resource with which to unravel the processes governing planet formation. 

\section*{Acknowledgements}

We thank the anonymous referee for a considered report which substantially improved the clarity of the manuscript. AJW and AR have been supported by the Royal Society through a University Research Fellowship grant number URF\textbackslash R1\textbackslash 241791. LMS and MB have received funding from the European Research Council (ERC) under the European Union's Horizon 2020 research and innovation programme (PROTOPLANETS, grant agreement No. 101002188). This work made use of \textsc{numpy} \citep{Harris_ea_2020}, \textsc{scipy} \citep{Virtanen_ea_2020}, \textsc{matplotlib} \citep{Hunter_2007}, \textsc{astropy} \citep{Astropy_ea_2013,Astropy_ea_2018}, \textsc{pandas} \citep{pandas_ea_2020}, \textsc{lifelines} \citep{DavidsonPilon_ea_2021}, \textsc{PyTorch} \citep{Paszke_ea_2019}, \textsc{dynesty} \citep{Speagle_2020} and \textsc{corner} \citep{ForemanMackey_ea_2016}.

%%%%%%%%%%%%%%%%%%%%%%%%%%%%%%%%%%%%%%%%%%%%%%%%%%
\section*{Data Availability}

{The data used in this manuscript is the publicly available database presented by \citet{stapper_ea_2026}.}

%%%%%%%%%%%%%%%%%%%% REFERENCES %%%%%%%%%%%%%%%%%%

% The best way to enter references is to use BibTeX:
\bibliographystyle{aa}
\bibliography{discs_bibliography} % if your bibtex file is called example.bib

% Alternatively you could enter them by hand, like this:
% This method is tedious and prone to error if you have lots of references
%\begin{thebibliography}{99}
%\bibitem[\protect\citeauthoryear{Author}{2012}]{Author2012}
%Author A.~N., 2013, Journal of Improbable Astronomy, 1, 1
%\bibitem[\protect\citeauthoryear{Others}{2013}]{Others2013}
%Others S., 2012, Journal of Interesting Stuff, 17, 198
%\end{thebibliography}

%%%%%%%%%%%%%%%%%%%%%%%%%%%%%%%%%%%%%%%%%%%%%%%%%%

%%%%%%%%%%%%%%%%% APPENDICES %%%%%%%%%%%%%%%%%%%%%

\begin{appendix}
\nolinenumbers
\section{Model families}
\label{app:model_families}

We describe individual models as a single disc population, which is describes by a set of parameters that generate a distribution of individual discs. The parameters these models all have in common are the median initial
gas mass $M_0$, its logarithmic scatter
$\sigma_{M,0}$~(dex), the median characteristic evolution (accretion) timescale
$ \tev$, and its log-scatter $\sigma_{\tev}$~(dex).
Individual disc masses and timescales are drawn from lognormal distributions
parameterised by these quantities; ages are drawn uniformly on $[0,\,t_{\rm age\,max}]$. For models with dust depletion, we consider the parameter $\sigma_\delta$~(dex) that relates apparent dust mass to gas
mass via
\begin{equation}
    \Mdust = \delta_{\rm dtg}\,M\,10^{-\delta},
    \qquad \delta \sim \mathrm{Exp}(\sigma_\delta),
\end{equation}
where $\delta_{\rm dtg}=0.01$ is the assumed global dust-to-gas ratio. Other parameters vary by the type of model we consider. 

\subsection{Viscous Models}
\label{section:viscous_models_appendix}

We first consider a simple, viscously evolving disc with constant viscous $\alpha$ and a constant `wind' mass-loss rate $\dot{M}_{\rm wind}$, which is a sink mass that could capture all non-accretion mass-loss. We assume that the wind removes mass such that the overall surface density is reduced by a constant factor. Then the similarity solutions \citep{Lynden-Bell_Pringle_1974} imply:
\begin{equation}
    \frac{dM}{dt} = -\frac{M}{2(\tev + t)} - \dot{M}_{\rm wind},
\end{equation}
with exact solution
\begin{equation}
    M(t) = \frac{M_0\sqrt{\tev}
              - \tfrac{2}{3}\dot{M}_{\rm wind}\bigl[(\tev+t)^{3/2} - \tev^{3/2}\bigr]}
             {\sqrt{\tev+t}},
\end{equation}
and stellar accretion rate $\Mdot_* = M / [2(\tev+t)]$.  While our prescription neglects that wind-driven mass-loss may be preferentially driven from the inner disc, this would effectively reduce the accretion rate at fixed disc mass. Since we will already struggle to produce sufficiently high accretion rates for a given disc mass, our model can be considered optimistic. Our viscous model introduces a single free parameter on top of the fiducial parameters described in Section~\ref{sec:model_fams}: $\dot{M}_{\rm wind}$.

\subsection{MHD Wind Models}
\label{sec:MHDwindmodels}
\citet{Tabone_ea_2022} introduced self-similar models for discs where angular momentum is not transported by a viscosity, but via the extraction of high angular momentum material in a magnetohydrodynamic (MHD) wind (or in combination with viscosity). We consider here purely MHD wind driven evolution, introducing $\omega$ as a free parameter, which is the power-law index that connects the effective wind $\alpha$ to the surface density of the disc. For a constant-$\alpha$ MHD disc with $\omega=0$,
\begin{equation}
    M(t) = M_0\,\exp\!\left[-\frac{t}{2\tev}\right],
\end{equation}
with $\Mdot_* = M/[(1+\fM)\cdot 2\tev]$ and $\Mdot_{\rm wind} = \fM\,\Mdot_*$. For $\omega>0$:
\begin{equation}
    M(t) = M_0\left[1 - \frac{\omega\,t}{2{\tev}}\right]^{1/\omega}.
\end{equation}
Here $\fM$ is constant in time for our pure wind model. This model therefore has additional free parameters $\fM$ and $\omega$ on top of the fiducial parameters (Section~\ref{sec:model_fams}).

\subsection{Viscous Accretion Burst Models}
\label{sec:viscous_burst}
We will show conclusively that neither viscous nor MHD wind driven disc evolution can explain the Herbig disc population, particularly struggling to reproduce apparently short accretion time-scales given the required disc ages. One way to produce these short accretion time-scales in some discs could be to invoke short-lived accretion bursts which temporarily increase the accretion rate. We investigate whether this is a plausible solution by introducing a highly flexible model for stochastic outbursts via a non-homogeneous Poisson process (NHPP) with differential rate
\begin{equation}
    \lambda(t) = \frac{1}{\tauref}\exp\!\left(-\frac{t}{\tausf}\right),
\end{equation}yielding an integrated mean cumulative number of events:
\begin{equation}
\label{eq:Lambda}
    \Lambda(t) = \frac{\tausf}{\tauref}\left(1 - e^{-t/\tausf}\right).
\end{equation}Inverting equation~\ref{eq:Lambda} allows us to draw event times $t_k = - \tausf \ln ( 1- u_k \tauref/\tausf)$, where $u_k$ are drawn from a uniform distribution between 0 and \chg{$\Lambda(t_\mathrm{age})$}, and $k = 1,\dots, N$ where $N\sim \text{Poisson}(\Lambda(t_\mathrm{age}))$. Here $t_\mathrm{age}$ is the age of a given star-disc system. This formulation is intended to emulate the expected behaviour of accretion variability, that the time-scales are initially short and increase with age. Although we might expect bursts to be correlated in true systems, in practice this would reduce the capacity of our model to reproduce a large number of highly accreting sources, as discussed in Section~\ref{sec:caveats}. Our model should therefore be seen as optimistic.

We then consider a mass packet $\Delta M_k $ drawn from a log-normal distribution:
\begin{equation}
    \log \Delta M_k = \langle \log {\Delta M_0}\rangle - \frac{t_k}{\tausf \ln 10} + \sigma_\mathrm{\Delta M} v_k,
\end{equation}where $v_k \sim \mathcal{N}(0,1)$. We remove this mass immediately from the disc, yielding a new mass $M_\mathrm{new}$, and add it to a `burst reservoir', which decays with rate $\dot{M}_\mathrm{burst} = M_\mathrm{burst}/\tau_\mathrm{burst}$. A floor is applied so that $M_\mathrm{new}> 0$, and the burst mass is limited in this way. We then define a new effective disc age which is determined by finding the age that the disc would have at $M_\mathrm{new}$ if there had been no accretion bursts. When we include the mass-loss in the wind, this new time:
\begin{equation}
    t_\mathrm{eff} = \max(0,\, u^2 - {\tev}).
\end{equation}
where:
\begin{equation}
    u =\left({-\tfrac{q}{2} + \sqrt{D}}\right)^{1/3} + \left({-\tfrac{q}{2} - \sqrt{D}}\right)^{1/3},
    \label{eq:teff-wind}
\end{equation}for 
\begin{equation}
  D \equiv (q/2)^2 + (p/3)^3 , \qquad p \equiv \frac{3M_{\rm new}}{2\dot{M}_{\rm wind}},
    \qquad
    q \equiv -\frac{3A}{2\dot{M}_{\rm wind}} ,
\end{equation}and
\begin{equation}
     A \equiv M_0\sqrt{\tev} + \tfrac{2}{3}\dot{M}_{\rm wind}\,\tev^{3/2}.
\end{equation}Then, immediately after the burst, the accretion rate onto the star is:
\begin{equation}
    \dot{M}_* = \frac{M_\mathrm{new}}{2(\tev +t_\mathrm{eff})} + \frac{{M_\mathrm{burst}}}{\tau_\mathrm{burst}}.
\end{equation} The additional parameters in this model are  $\dot{M}_{\rm wind}$, $\tauref$, $\tausf$, $\langle \log {\DeltaM}_0 \rangle$, $\sigma_{\DeltaM}$ and $\tauburst$ (see Table~\ref{tab:param_defs}).

In this way, we can evolve the disc through the combination of piecewise analytic solutions between burst events. While no such model can fully capture all of the diverse physics that may influence disc evolution, our prescription is both highly flexible and computationally efficient. One assumption we have made is that accretion bursts are uncorrelated on short time-scales and homogeneously applied to all discs. This is probably not the case for physical accretion variability, which may be driven, for example, by magnetic duty cycles or companions \citep{Bell_Lin_1994,Clarke_ea_1996,Armitage_ea_2001, DAngelo_ea_2010}. In principle, we could attempt to capture this kind of correlation. However, in the same spirit as for the non-bursting viscous and MHD models, our choice this model family is optimistic for producing short accretion time-scale discs. Correlated bursts would more rapidly decrease the mass reservoir available for the short, high accretion rate epochs in some discs, while leaving some higher mass discs less affected. We would expect the overall effect to be reduced prevalence of short accretion time-scale discs across a whole population. 

\subsection{MHD Accretion Burst Models}

We simplify an accretion burst model in the MHD case by restricting $\omega=0$. In this case, we can write:
\begin{equation}
    \frac{dM}{dt} = -\frac{[1+B(t)]\,M}{2\tev},
    \qquad
    B(t) = \sum_k \Delta B_k\,e^{-(t-t_k)/\tauburst},
\end{equation}where
\begin{equation}
    \Delta B_k = \frac{2\tev}{\tauburst}\,\frac{\DeltaM_k}{M_{\rm new}}.
    \label{eq:boost-epd}
\end{equation}This has an analytic solution at a given time $t$ after the disc has been reset to $M_\mathrm{new}$ at time $t_\mathrm{new}$, before a new packet is delivered:
\begin{equation}
    M(t) = M_\mathrm{new}\,\exp\!\left[-\frac{t-t_\mathrm{new}}{2\tev}\right]
    \prod_{k:\,t_k\le t}
    \exp\!\left\{-\frac{\DeltaM_k}{M_{\rm new}}
    \Big[1-e^{-(t-t_k)/\tauburst}\Big]\right\}
    \label{eq:analytic-solution}
\end{equation}
and yields an analogous prescription to the viscous evolution case, where the burst packet $\DeltaM_k$ is accreted on a time-scale $\tauburst$. The remaining disc mass evolves similarly to how it would have evolved without the accretion burst.

\subsection{Viscous Replenished Models}
\label{section:viscrep_models}
To model replenished discs, we again take the same approach as for the accretion burst discs. We draw event times and packet masses as described in Section~\ref{sec:viscous_burst}, but this time we add this mass to the overall disc mass without defining any accretion burst. The effective age of the disc $t_\mathrm{eff}$ decreases instead of increasing, meaning the overall lifetime of the disc is extended. For this model family we have all the same additional parameters as described in Section~\ref{sec:viscous_burst}, but without $\tauburst$.

\chg{
\label{sec:reset_test}
Resetting the disc to the similarity solution at $t_\mathrm{eff}$, is a convenient approach to follow for a 0D model, but carries with it implicit consequences. In particular, it effectively resets the disc characteristic radius, which in the viscous disc case is $R_\mathrm{c}(t_\mathrm{eff}) = R_\mathrm{c,0}(1+t_\mathrm{eff}/\tev)$. Each replenishment event then both adds mass and makes the disc more compact. This approximates a picture where the fresh captured material itself has low angular momentum  and is mixed into the disc on a short timescale. If material is captured via Bondi-Hoyle-Lyttleton accretion with capture radius of $\sim10^{2}-10^{3}$~au, as we would expect \citep{Winter_ea_2024a}, then this is probably a reasonable assumption. Cloud material on these scales likely has lower residual specific angular momentum than the disc \citep[e.g.][]{Padoan_ea_2025}. However, if the specific angular momentum added to the disc is high, then this would lead to lower accretion rates for a fixed disc mass \citep{Gupta_ea_2026}. We note that purely wind-driven discs with constant $\alpha$ do not spread \citep{Tabone_ea_2022}. Conversely to the viscous case, if very low specific angular momentum material is added, this may in fact cause a contraction and shortening of the accretion time-scale with respect to our models, alleviating the necessity of the long period of replenishment discussed in Section~\ref{sec:replenishment}.}

\subsection{MHD Replenished Models}

Analogously to the viscous replenishment models, we reset the disc clock during replenishment events also for the MHD wind models. This is trivial for $\omega=0$. For $\omega>0$ the disc follows the
$\sigma$-dependent solution $M(t)=M_0[1-\omega t/(2{\tev})]^{1/\omega}$, whose
decay rate $1/(2{\tev}-\omega t)$ is not  time-translation invariant. We can reset the clock
by inverting the surface density-dependent solution directly for $t_{\rm eff}$:
\begin{equation}
    t_{\rm eff} = \frac{2{\tev}}{\omega}\left[1-\left(\frac{M_{\rm new}}{M_0}\right)^{\omega}\right].
\end{equation}

\subsection{FUV-accelerated Viscous Models}
\label{sec:brittain_appendix}

\citet{Brittain_ea_2026} proposed that increasing accretion rates as intermediate-mass pre-main-sequence stars contract onto the main sequence as a solution to the Herbig lifetime problem. 
In this scenario, higher ionisation rates due to higher FUV fluxes drive more vigorous MHD winds or magneto-rotational instability \citep[MRI --][]{Perez-Becker_Chiang_2011, Bai_Stone_2013}. 
Following \citet{Brittain_ea_2026}, we add a second accretion term to the pure viscous model of Section~\ref{section:viscous_models_appendix}, in place of that model's constant external wind:
\begin{equation}
    \frac{dM}{dt} = -\frac{M}{2(\tev+t)} - \dot{M}_{\rm FUV}(t), \qquad
    \dot{M}_{\rm FUV}(t) = \AFUV\left(\frac{\LFUV(t)}{L_\odot}\right)^{1/2}.
\end{equation}Here $ \dot{M}_* = -dM/dt $ is the accretion rate. The mass equation via the integrating-factor substitution $u=\sqrt{\tev+t}$ is:
\begin{equation}
    M(t)\sqrt{\tev+t} = M_0\sqrt{\tev} - \int_0^t \dot{M}_{\rm FUV}(t')\sqrt{\tev+t'}\,dt',
\end{equation}
which we evaluate numerically. 

The FUV luminosity is given by $\LFUV(t) = 4\pi R_\star(t)^2 F_{\rm FUV}(T_{\rm eff}(t), \log g(t))$, where $F_{\rm FUV}$ is the stellar surface flux integrated blueward of 2100\,\AA{} from a \citet{Coelho_2014} theoretical stellar-atmosphere grid, and we adopt $(T_{\rm eff}(t), R_\star(t))$ from a solar-metallicity \citet{Siess_ea_2000} pre-main-sequence evolutionary track at the star's mass and age. 
Since this is the only one of our model families in which the disc's properties depend on the star's evolutionary state, we draw stellar mass for each simulated system from a Kroupa initial mass function \citep{Kroupa_2001} restricted to our sample's mass range $1.5$--$4\,M_\odot$.

The initial gas mass $M_0$ and viscous timescale $\tev$ are drawn from the same log-normal population distributions, with the same names and prior ranges, as every other model family (Table~\ref{tab:param_defs}). 
They are not tied to stellar mass, since our sample's mass range spans only a factor few. 
The FUV amplitude $\AFUV$ is likewise drawn per star from a log-normal population distribution, with median $\langle\AFUV\rangle$ and dex-scatter $\sigma_{\rm FUV}$ (Table~\ref{tab:param_defs}).
This allows star-to-star variation in the strength of the FUV-driven channel (e.g.\ from unmodelled scatter in disc geometry or X-ray/FUV activity at fixed stellar mass and age).

\subsection{Parameter distributions}

Among the parameters listed above, some are fixed to be constant between discs: $\dot{M}_\mathrm{wind}$, $f_M$, $\omega$, $\tauburst$, $\tau_\mathrm{decay}$, $\tau_\mathrm{rate,0}$. Others are drawn from a log-normal distribution to produce a population for a given parameter set: $M_0$, $\tev$, $\Delta M_0$, $\AFUV$. These latter are then described by two parameters: the log-mean and the scatter. {The dust depletion $\delta$ (in dex) is drawn from an exponential distribution with scale $\sigma_\delta$, so is described by a single parameter.}

\section{Surrogate model}
\label{app:CNN}
\subsection{Dataset generation}
\label{ssec:dataset_generation}

To build our training set, we draw our parameters from a Sobol grid of $2^{15}$ different parameter space combinations. 
For each Sobol point we draw $2\times10^4$ independent (initial gas mass, evolution timescale, etc.) realisations, and evaluate each on a grid of $300$ ages spanning $0$--$40$~Myr.
From this grid, we extract two things:
\begin{enumerate}
    \item \textit{{2D histogram:}} $ \bm{h}_{i} \in \R^{n_{\Mdot} \times n_M}$ in
    $(\log\Mdot_*,\,\log\Mgas)$ bins, normalised and marginalised over all ages. We adopt $n_{\Mdot} = n_M = {32}$, spanning $\log(\Mdot_*/\Msun\,{\rm yr}^{-1}) \in [-11, -3]$ and $\log(\Mgas/\Msun) \in [-6, 1]$ for every model family.
    \item \textit{{Mean disc lifetime:}} $\bar{\tau}_i$, which is the fraction of objects with
$\log(\Mdot_*/\Msun\,\mathrm{yr}^{-1}) > -9.5$, multiplied by
    $t_{\rm age\,max} = 40$~Myr. We choose $-9.5$ as our lower threshold because empirically there are no Herbig stars in our sample below this value.
\end{enumerate}

\subsection{Input encoding}

The surrogate learns a mapping
\begin{equation}
    f:\;\boldtheta \;\longmapsto\;
    \bigl(\hat{p}_{ij}(\boldtheta),\;\hat{\bar{\tau}}(\boldtheta)\bigr),
\end{equation}
where $\hat{p}_{ij}$ is a normalised probability over the $n_{\Mdot}\times n_M$
histogram bins and $\hat{\bar{\tau}}$ is the predicted mean disc lifetime.  We adopt a convolutional decoder because the
output is a 2D spatial map.  However, the input is a low-dimensional parameter vector. FiLM conditioning \citep{Perez_ea_2017} provides a shared encoding of the
parameter vector supplied to each spatial scale, avoiding this context loss at deeper levels. 

Before training, every parameter vector $\boldtheta$ is
standardised with respect to the training data:
\begin{equation}
    \hat{x}_k = \frac{x_k - \mu_k}{\sigma_k},
    \qquad k = 1,\ldots,d,
\end{equation}
where $x_k$ is the $k$-th parameter,
$\mu_k$ and $\sigma_k$ are its mean and standard deviation over the training set. The normalised vector $\hat{\bx} \in \R^d$ is mapped to
$\bz \in \R^{d_h}$ by a two-layer multi-layer perceptron (MLP) with hidden dimension $d_h=512$, Gaussian Error Linear Unit (GELU) activations and a final layer normalisation:
\begin{align}
    \mathbf{h}_1 &= \mathrm{GELU}(W_1\hat{\bx} + b_1), \quad W_1 \in \R^{d_h \times d}, \\
    \mathbf{h}_2 &= \mathrm{GELU}(W_2\mathbf{h}_1 + b_2), \quad W_2 \in \R^{d_h \times d_h}, \\
    \bz &= \mathrm{LayerNorm}(\mathbf{h}_2).
\end{align} 
A separate linear projection maps the latent code to a lower-dimensional
{context vector} $\mathbf{c} \in \R^{d_c}$ ($d_c = 128$):
\begin{equation}
    \mathbf{c} = \mathrm{GELU}(W_c\,\bz + b_c), \quad W_c \in \R^{d_c \times d_h}.
\end{equation}
This context vector is shared across all FiLM blocks in the CNN decoder, ensuring 
every layer and every spatial resolution has direct access to the input parameters, while 
we reduce the dimension $d_h \rightarrow d_c$ to reduce the number of model parameters.

\subsection{CNN architecture}

The decoder begins at a spatial resolution of $4\times4$.  The latent code $\bz$
is projected to a dense feature map of shape $(C_{\rm seed}, 4, 4)$ via a linear
layer followed by a reshape:
\begin{equation}
    \mathbf{H}_0 = \mathrm{reshape}\bigl(W_s\,\bz + b_s\bigr)
    \;\in\; \R^{C_{\rm seed} \times 4 \times 4},
    \quad
    C_{\rm seed} = C \cdot 2^{n_{\rm blocks} - 1},
\end{equation}
where $C=64$ is the base channel count and $n_{\rm blocks} =
\log_2(n_{\Mdot}/4)$ is the number of upsample blocks needed to reach the target
spatial resolution.  For $n_{\Mdot} = {32}$ bins, $n_{\rm blocks} = {3}$ and
$C_{\rm seed} = {256}$.

The feature map is progressively upsampled from $4\times4$ to
halves the channel count and doubles the spatial resolution.  For block $b$, with
input $\mathbf{H}_b \in \R^{C_b \times H_b \times W_b}$ and output
$\mathbf{H}_{b+1} \in \R^{C_{b+1} \times 2H_b \times 2W_b}$ where
$C_{b+1} = C_b/2$, the computation is:

\begin{enumerate}
    \item \textit{Transposed convolution:} Adopting a kernel size $4\times4$, stride 2, and padding 1 doubles the spatial resolution:
\begin{equation}
    \tilde{\mathbf{H}} = \mathrm{ConvTranspose2d}(\mathbf{H}_b)
    \;\in\;\R^{C_{b+1} \times 2H_b \times 2W_b}.
\end{equation}
Stride 2 means the input is padded with zeros between every pair of adjacent
pixels before the convolution is applied, effectively inserting learned
interpolation weights.
   \item \textit{Batch normalisation:} We apply normalisation:
\begin{equation}
    \hat{H}_{c,i,j} = \frac{\tilde{H}_{c,i,j} - \mu_c}{\sqrt{\sigma^2_c + \epsilon}},
\end{equation}
where $\mu_c$ and $\sigma^2_c$ are the mean and variance of channel $c$ across
the batch and spatial dimensions.  
\item \textit{GELU activation:} A non-linear activation is applied after normalisation:
\begin{equation}
    \breve{\mathbf{H}} = \mathrm{GELU}(\hat{\mathbf{H}}).
\end{equation}
\item \textit{Feature-wise Linear Modulation:} FiLM modulates each feature map channel
independently using scale ($\gamma$) and shift ($\beta$) vectors derived from
the context:
\begin{equation}
    \begin{pmatrix}{\gamma} \\ {\beta}\end{pmatrix}
    = W_{\rm FiLM}\,\mathbf{c} + b_{\rm FiLM},
    \quad W_{\rm FiLM} \in \R^{2C_{b+1} \times d_c},
\end{equation}
\begin{equation}
    \mathbf{H}_{b+1} = \bigl(1 + {\gamma}\bigr)\odot\breve{\mathbf{H}}
    + {\beta},
\end{equation}
where $\odot$ is element-wise multiplication, with ${\gamma}$ and
${\beta}$ broadcast over the spatial dimensions $(H, W)$.  We use $(1 +
\gamma)$ rather than $\gamma$ so that
$\gamma = 0$ and $\beta = 0$ the block acts as identity modulation.  This makes training more stable
early on and allows the conditioning signal to be gradually learned \citep{Perez_ea_2017, Dyah_ea_2025}. The context vector $\mathbf{c}$ is derived directly from the parameter vector $\boldtheta$. 
This means the feature maps at all scales are conditioned on the disc physics parameters.

\end{enumerate}

\subsection{Network outputs}

After $n_{\rm blocks}$ FiLM blocks the feature map has shape
$\R^{C/2 \times n_{\Mdot} \times n_M}$. We then collapse the channel dimension to a single logit map:
\begin{equation}
    \mathbf{L} = W_{\rm sp}\,\mathbf{H}_{n_{\rm blocks}}
    \;\in\;\R^{1 \times n_{\Mdot} \times n_M}.
\end{equation}
The logits are then flattened to a vector and passed through a log-softmax to
produce a normalised log-probability distribution over all $n_{\Mdot}\cdot n_M$
bins:
\begin{equation}
    \ln\hat{p}_{ij} = L_{ij} - \ln\!\sum_{i'j'}\exp(L_{i'j'}).
\end{equation}
The predicted distribution satisfies: $\sum_{ij}\hat{p}_{ij} = 1$ and $\hat{p}_{ij} > 0$ for all bins.

The mean disc lifetime is predicted from a latent code $\bz_\tau$ produced by a separate encoder, with the same architecture as the histogram encoder but its own weights, applied to $\hat{\bx}$, by a
separate two-layer MLP:
\begin{equation}
    \log\!\frac{\hat{\bar{\tau}}}{t_{\rm age\,max}}
    = W_4\,\mathrm{GELU}(W_3\,{\bz_\tau} + b_3) + b_4,
    \quad W_3 \in \R^{d_h/4 \times d_h}.
\end{equation}
The network predicts $\log(\hat{\bar{\tau}}/t_{\rm age\,max})$, the log of the
lifetime expressed as a fraction of the simulation time range.  This quantity is bounded above by zero
and avoids the sharp gradient changes near
zero that would occur if the raw lifetime were predicted directly.

\subsection{Loss and optimisation}

The adopted total loss should combine two terms:
\begin{equation}
    \mathcal{L} = \mathcal{L}_{\rm hist} + w_\tau\,\mathcal{L}_{\rm lifetime}.
\end{equation}After experimentation, we found that the histogram always dominates unless a very large $w_\tau$ is adopted. 
However, adopting a large $w_\tau$ had a negative impact on the surrogate performance. 
We therefore perform a two stage training, where we first optimise the histogram loss and ignore the lifetime. 
We then freeze the histogram component and fit for the lifetime{, so in practice the two loss terms are minimised separately and $w_\tau$ plays no role}.

\subsubsection{Dirichlet-Multinomial histogram loss.}
The problem with assigning a loss for the histogram output is that the number of points, 
and therefore uncertainties of the probability in each bins, vary greatly between parameter
choices. Standard cross-entropy loss treats each count as an independent
observation, which would weight a histogram build on a small number of surviving discs
equal to that with many. By contrast, Dirichlet-Multinomial loss accounts for the fact that the total
number of objects $N$ varies across parameter points and that the histogram bins
are draws from a shared distribution. This makes it more robust to parameter
regions where many discs have dispersed (small $N$) versus regions with dense
populations (large $N$).

We therefore model the histogram counts $n_{ij}$ in each bin as samples from a
Dirichlet-Multinomial distribution. Given predicted log-probabilities
$\log\hat{p}_{ij}$, the Dirichlet concentration parameters are
\begin{equation}
    \alpha_{ij} = \alpha_0\,\hat{p}_{ij},
\end{equation}
where $\alpha_0 > 0$ is a global concentration hyperparameter (after trial and error, we heuristically adopt $\alpha_0=2\times 10^3$).
The choice of $\alpha_0$ sets the sharpness of the effective prior over bin
count, where a large $\alpha_0$ means that predictions
that spread probability over many bins are penalised more heavily. The Dirichlet-Multinomial
negative log-likelihood for a single histogram with total count
$N = \sum_{ij} n_{ij}$ is
\begin{multline}
    \mathcal{L}_{\rm hist} = -\frac{1}{B}\sum_{b=1}^{B}\biggl[
        \ln\Gamma(\alpha_0)
        - \ln\Gamma(N_b + \alpha_0) \\
        + \sum_{ij}\bigl(\ln\Gamma(n_{ij,b} + \alpha_{ij,b})
                        - \ln\Gamma(\alpha_{ij,b})\bigr)
    \biggr],
\end{multline}
where $B$ is the batch size and $\Gamma$ is the Euler gamma function. 

\subsubsection{Lifetime MSE loss.}
The lifetime loss is mean-squared error in log-fraction space:
\begin{equation}
    \mathcal{L}_{\rm lifetime} = \frac{1}{B}\sum_{b=1}^{B}
    \left(\log\frac{\hat{\bar{\tau}}_b}{t_{\rm age\,max}}
    - \log\frac{\bar{\tau}_b}{t_{\rm age\,max}}\right)^2.
\end{equation}
Working in log-space gives equal weight to fractional errors across the full
range of lifetimes.

\subsubsection{Optimisation}

The model is trained with the Adam optimiser (learning rate $\eta=3\times10^{-4}$,
weight decay $\lambda=10^{-4}$). The data is split 80\,\%/10\,\%/10\,\%
(train/validation/test). {We halt training once the validation loss has failed to improve for {80} consecutive epochs.}

\subsection{Testing}
\label{ssec:testing}

For each test point, the surrogate predicts a normalised log-probability
$\log\hat{p}_{ij}$ over the $(\log \Mdot,\log M)$ histogram bins. The true bin occupancy for that
point, $n_{ij}$ (from $N$ surviving discs), is normalised to a probability
$p_{ij} = n_{ij}/N$, $N=\sum_{ij}n_{ij}$. The reported metric is the
Kullback--Leibler divergence \citep{Kullback1951} of the predicted distribution from the true one:
\begin{equation}
    D_{\mathrm{KL}}(p\,\|\,\hat{p}) = \sum_{ij} p_{ij}\left[
        \ln\bigl(p_{ij}+\epsilon\bigr) - \ln\hat{p}_{ij}
    \right],
    \qquad \epsilon = 10^{-10}.
\end{equation}
In the limit of large $N$, the KL divergence becomes analagous to the negative of a log-likelihood of the model given the data \citep{Cover_Thomas_2005}.

For the same test points, mean absolute error between the surrogate's
predicted lifetime $\hat{\bar\tau}$ and the simulated mean lifetime
$\bar\tau$:
\begin{equation}
    \mathrm{MAE}_\tau = \frac{1}{n_{\rm test}}\sum_i \left|\hat{\bar\tau}_i - \bar\tau_i\right|,
\end{equation}
reported in Myr, plus the Pearson correlation coefficient $r$ between
$\{\hat{\bar\tau}_i\}$ and $\{\bar\tau_i\}$ across the test set.

\begin{figure*}
    \includegraphics[width=0.9\textwidth]{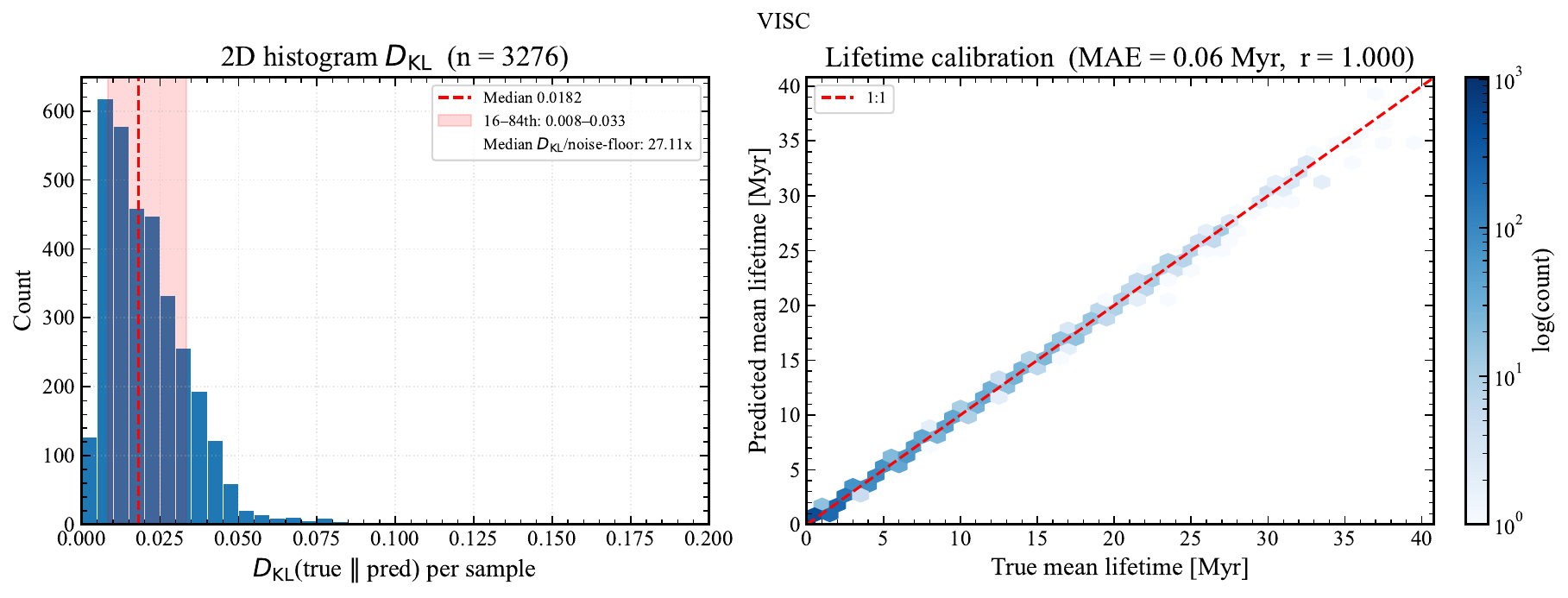}
    \caption{Summary statistics for the performance of our surrogate model for the simple viscous case (\texttt{VISC}) with respect to the sampled version. The left panel shows the Kullback-Leibler ($D_{\rm KL}$) divergence distribution for the test set, while the right hand side shows the comparison between the mean lifetime prediction and sampled value, where the count in each hexagonal bin is shown by the colour bar. }
    \label{fig:visc_test}
\end{figure*}

The results are summarised in \chg{Table~\ref{tab:surrogate_performance}}, while we show the distribution of the $D_{\rm KL}$ and MAE metrics visually for just the \texttt{VISC} model family in Figure~\ref{fig:visc_test} (other families look similar).
It is immediately clear that the lifetime prediction is generally accurate to within the observational uncertainty of the disc lifetime. 
The very small values of  $D_{\mathrm{KL}}$ reported in Table~\ref{tab:surrogate_performance} are also indicative of the surrogate's strong performance.

\begin{table}
\centering
\begin{tabular}{lrrr}
\toprule
Model &  $D_{\rm KL}$ & $D_{\rm KL}$  & LT  \\
 & Median & 16--84th pct. &  MAE (Myr) \\
\midrule
\texttt{VISC}              & 0.018          & 0.008--0.033         & 0.06  \\
\texttt{MHD}               & 0.025          & 0.012--0.051            & 0.05  \\
\texttt{VISC-BURST}        & 0.022          & 0.012--0.037         & 0.07  \\
\texttt{MHD-BURST}         & 0.025 & 0.016--0.040    & 0.05  \\
\texttt{VISC-REP}          & 0.022          & 0.014--0.033        & 0.18  \\
\texttt{MHD-REP}           & 0.033          & 0.020--0.050         & 0.13  \\
\texttt{BRITTAIN} & {0.026} & {0.017--0.035}  & 0.03 \\
\bottomrule
\end{tabular}
\caption{Summary of surrogate performance for each of our model families when applied to the test set data, sample size 3276.}
\label{tab:surrogate_performance}
\end{table}

%\begin{figure*}
  %  \includegraphics[width=0.9\textwidth]{figures/mhd_test_overview.pdf}
 %   \caption{As in Figure~\ref{fig:visc_test} but for the \texttt{MHD} model family.}
%\end{figure*}

%\begin{figure*}
 %   \includegraphics[width=0.9\textwidth]{figures/visc_bust_test_overview.pdf}
 %   \caption{As in Figure~\ref{fig:visc_test} but for the \texttt{VISC-BURST} model family.}
%\end{figure*}

%\begin{figure*}
 %   \includegraphics[width=0.9\textwidth]{figures/mhd_burst_test_overview.pdf}
 %   \caption{As in Figure~\ref{fig:visc_test} but for the \texttt{MHD-BURST} model family.}
%\end{figure*}

%\begin{figure*}
 %   \includegraphics[width=0.9\textwidth]{figures/visc_rep_test_overview.pdf}
 %   \caption{As in Figure~\ref{fig:visc_test} but for the \texttt{VISC-REP} model family.}
%\end{figure*}

%\begin{figure*}
 %   \includegraphics[width=0.9\textwidth]{figures/mhd_rep_test_overview.pdf}
 %   \caption{As in Figure~\ref{fig:visc_test} but for the \texttt{MHD-REP} model family.}
 %   \label{fig:mhd-rep_test}
%\end{figure*}

%\begin{figure*}
  %  \includegraphics[width=0.9\textwidth]{figures/brittain_test_overview.pdf}
  %  \caption{As in Figure~\ref{fig:visc_test} but for the \texttt{BRITTAIN} FUV-accelerated model family.}
    %    \label{fig:brittain_test}
%\end{figure*}

\begin{figure*}
    \includegraphics[width=\textwidth]{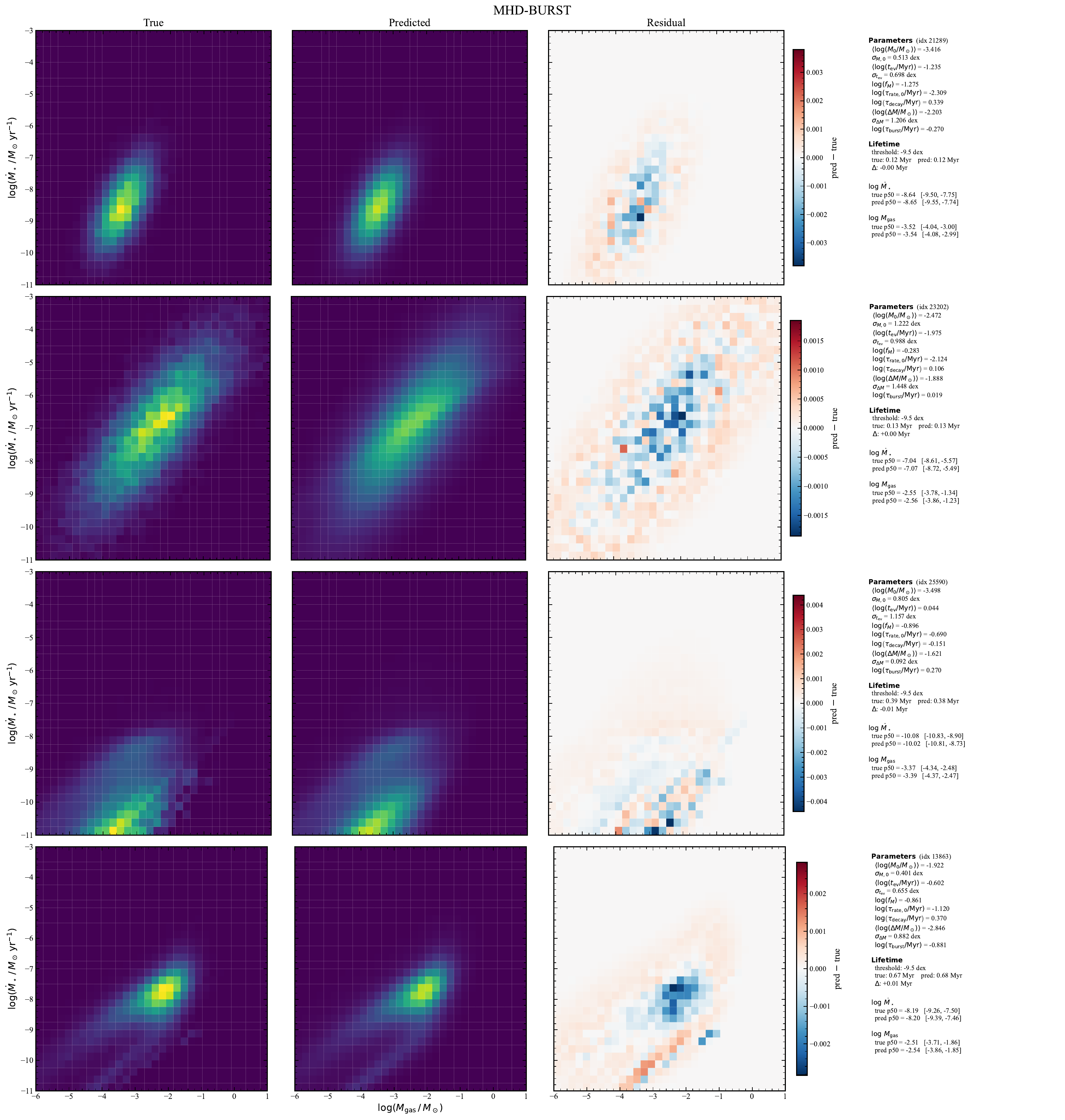}
    \caption{Example comparisons between test data and surrogate predictions for the \texttt{MHD-BURST} model family. Residuals are small relative to the true distribution's peak in all four cases, consistent with this family's low median $D_{\rm KL}$ under the age-grid sampling described in Section~\ref{ssec:dataset_generation}.}
\end{figure*}

\section{Parameter space exploration}

\label{app:exploration}

We perform a nested sampling exploration of the parameter space using our surrogate model, in order to establish a global evidence assessment over what may be a complex likelihood terrain. Let $\hat{p}_{ij}(\boldtheta)$ be the surrogate-predicted normalised 2D probability
and $\hat{\bar{\tau}}(\boldtheta)$ the predicted mean lifetime.  The log-likelihood
has two terms:

\subsection{Population histogram term.}
For each observed source $k$ with measured $(\log\Mdot_{k}^{\rm obs},\log\Mdustk^{\rm obs})$ and Gaussian uncertainties
$(\sigma_{\Mdot,k}, \sigma_{\Mdust,k})$, pre-computed normalised weight vectors
over the surrogate bins are defined as
\begin{align}
    &w_{\Mdot,k,i} \propto \exp\!\left[-\frac{(c_i^{\Mdot} - \log\Mdot_k^{\rm obs})^2}{2\sigma_{\Mdot,k}^2}\right],
    \quad\\ 
    &w_{M,k,{l}} \propto \exp\!\left[-\frac{({c_l^{\Mdust}} - {\log\Mdustk^{\rm obs}})^2}{2{\sigma_{\Mdust,k}^2}}\right],
\end{align}
where $c_i^{\Mdot}$ and ${c_l^{\Mdust}}$ are the bin centres. The dust-mass bins have the same width $\Delta_M$ as the gas-mass bins, with edges $e_l^{\Mdust}$ offset from the gas-mass bin edges by exactly $\log\delta_{\rm dtg}$ and extended to lower masses.  Before use, $\hat{p}_{ij}$ is smoothed with a Gaussian kernel of width 0.5 bins, bins with $\log\Mdot_* < -9.5$ (the lifetime threshold, Appendix~\ref{ssec:dataset_generation}) are set to zero, and the result is renormalised to a density $\hat{f}_{ij} = \hat{p}_{ij}/(\Delta_{\Mdot}\Delta_M)$ of the surviving population.  The depletion
kernel $K_{jl}$ encodes the conversion from gas mass to
observed dust mass, as the probability that gas-mass bin $j$ is depleted into dust-mass bin $l$:
\begin{align}
    &{K_{jl} = F\!\left(c_j^M + \log\delta_{\rm dtg} - e_l^{\Mdust}\right) - F\!\left(c_j^M + \log\delta_{\rm dtg} - e_{l+1}^{\Mdust}\right),}\\
     &{F(x) = 1 - e^{-\max(x,0)/\sigma_\delta},}
\end{align}
representing a one-sided exponential distribution for the dust depletion, integrated over each dust-mass bin.  Probability depleted below the lowest dust-mass bin is retained in a single additional bin, so $K$ conserves probability.  For
detected sources the likelihood contribution is
\begin{equation}
    p_k(\boldtheta) = \sum_{i,j,l}
    w_{\Mdot,k,i}\;{\hat{f}_{ij}}(\boldtheta)\;K_{jl}\;w_{M,k,l}.
\end{equation}
For upper-limit sources the likelihood is the survival probability integrated over $\log\Mdust$ below the upper-limit threshold{, $\sum_{i,j} w_{\Mdot,k,i}\,\hat{f}_{ij}\,\Delta_M\,[1-F(c_j^M + \log\delta_{\rm dtg} - \log\Mdustk^{\rm UL})]$}. \chg{Where the accretion rate is an upper limit, the probability density is integrated over $\log\Mdot_* \leq \log\Mdot_k^{\rm UL}$.}

\subsection{Lifetime constraint.}
The predicted lifetime is compared to the observational constraint via an
asymmetric log-normal penalty.  We define this via the
percentiles $(\tau_{16},\tau_{50},\tau_{84})$ from the power-law posterior $\tau = \tau_0\,(M_*/M_0)^\alpha$ obtained by \citet{stapper_ea_2026}. The constraint is evaluated at the median stellar mass in our mass range $1.5-4\, M_\odot$ from a
\citep{Kroupa_2001} IMF ($2.12\,\Msun$). The median and $\pm 1\sigma$ range for stars of this mass is:  $4.2^{+0.79}_{-0.66}$~Myr. 

The total log-likelihood is
\begin{equation}
    \ln\mathcal{L}(\boldtheta) = \sum_k \ln p_k(\boldtheta) + w_\tau\,\ln\mathcal{L}_\tau(\hat{\bar{\tau}}(\boldtheta){)} {+ \ln\mathcal{L}_{\rm gas}}(\boldtheta),
\end{equation}where we will denote $w_\tau = f_\tau N_\mathrm{obs}$, for $N_\mathrm{obs}$ \chg{the number of observed sources} and $f_\tau$ a tuning parameter. \chg{The final term is a soft prior against unphysically massive discs, $\ln\mathcal{L}_{\rm gas} = -100\,f_{>0.5}$, where $f_{>0.5}$ is the fraction of the predicted surviving population with gas-mass bin centres above $0.5\,\Msun$.} In principle, we should weight the lifetime likelihood by a factor comparable to the number of observations to avoid it becoming negligible as the number of observational points increase. Through experimentation, $f_\tau=1$ achieves a likelihood around the MAP solutions which fairly balanced between lifetime and mass-accretion rate components. However, the net effect is that this forces the sampler into a very narrow range of lifetimes. Heuristically, we adopt $f_\tau = 0.25$ throughout.

\subsection{Prior and sampler}

We apply a nested sampling algorithm to sample the parameter space \citep{Skilling_2004}. The prior is uniform over the full nominal internal-coordinate box used during Sobol training. We use \textsc{dynesty}\footnote{\url{https://zenodo.org/records/21417233}} \citep{Speagle_2020} with the stopping criterion $\Delta\ln Z < 0.5${, using dynamic nested sampling with 400 initial live points and random-walk proposals}.

At every likelihood evaluation, the single detection or upper-limit term with the lowest log-probability (pooled across both types) is dropped before summing the remaining terms into $\ln\mathcal{L}$, so that no more than one outlier source can dominate the fit at any given $\boldtheta$; which source this is can vary between models and between posterior samples, since it depends on $\boldtheta$. This replaces a fixed pre-selected two-source exclusion used in earlier versions of this analysis: all sources in our sample, including those two, are retained in the fitted data throughout.

\section{Best-fit surrogate validation}
\label{app:bestfit-surrogate}
\begin{table}
\centering
\small
\begin{tabular}{llrrr}
\toprule
Model & Comp. & Surrogate & Direct (mean $\pm$ std) & Diff \\
\midrule
\texttt{VISC} & Det. & { -212.06} & { -211.31 $\pm$ 0.01} & { -0.75} \\
 & ULs & { -45.18} & { -44.97 $\pm$ 0.01} & { -0.20} \\
 & LT & { 19.07} & { 18.59 $\pm$ 0.04} & { +0.49} \\
 & Gas & { -3.00} & { -2.93 $\pm$ 0.02} & { -0.07} \\
 & Tot. & { -241.17} & { -240.63 $\pm$ 0.03} & { -0.54} \\
\addlinespace
\texttt{MHD} & Det. & { -208.88} & { -208.25 $\pm$ 0.32} & { -0.63} \\
 & ULs & { -39.87} & { -40.40 $\pm$ 0.13} & { +0.53} \\
 & LT & { 19.03} & { 19.48 $\pm$ 0.19} & { -0.45} \\
 & Gas & { -2.77} & { -2.37 $\pm$ 0.03} & { -0.40} \\
 & Tot. & { -232.48} & { -231.54 $\pm$ 0.16} & { -0.94} \\
\addlinespace
\texttt{VISC-BURST} & Det. & { -191.49} & { -216.62 $\pm$ 0.07} & { +25.13} \\
 & ULs & { -40.02} & { -46.07 $\pm$ 0.03} & { +6.05} \\
 & LT & { 19.69} & { 19.01 $\pm$ 0.08} & { +0.68} \\
 & Gas & { -0.18} & -0.03 $\pm$ 0.00 & { -0.14} \\
 & Tot. & { -211.99} & { -243.71 $\pm$ 0.17} & { +31.72} \\
\addlinespace
\texttt{MHD-BURST} & Det. & { -195.14} & { -208.53 $\pm$ 0.41} & { +13.39} \\
 & ULs & { -40.11} & { -44.58 $\pm$ 0.14} & { +4.48} \\
 & LT & { 19.48} & { 8.43 $\pm$ 1.41} & { +11.05} \\
 & Gas & { -2.82} & { -1.15 $\pm$ 0.02} & { -1.67} \\
 & Tot. & { -218.59} & { -245.83 $\pm$ 1.92} & { +27.25} \\
\addlinespace
\texttt{VISC-REP} & Det. & { -173.11} & { -175.02 $\pm$ 0.03} & { +1.91} \\
 & ULs & { -43.28} & { -45.02 $\pm$ 0.01} & { +1.74} \\
 & LT & { 19.63} & { 19.15 $\pm$ 0.01} & { +0.49} \\
 & Gas & -0.00 & { -0.00 $\pm$ 0.00} & -0.00 \\
 & Tot. & { -196.75} & { -200.89 $\pm$ 0.02} & { +4.14} \\
\addlinespace
\texttt{MHD-REP} & Det. & { -170.91} & { -170.79 $\pm$ 0.35} & { -0.12} \\
 & ULs & { -40.23} & { -41.92 $\pm$ 0.16} & { +1.70} \\
 & LT & { 19.59} & { 19.40 $\pm$ 0.19} & { +0.20} \\
 & Gas & { -0.20} & { -0.20 $\pm$ 0.04} & -0.00 \\
 & Tot. & { -191.74} & { -193.51 $\pm$ 0.28} & { +1.77} \\
\addlinespace
\texttt{BRITTAIN} & Det. & { -205.72} & { -208.01 $\pm$ 0.17} & { +2.29} \\
 & ULs & { -33.07} & { -33.75 $\pm$ 0.07} & +0.68 \\
 & LT & { 19.60} & { 19.02 $\pm$ 0.20} & { +0.58} \\
 & Gas & { -1.89} & { -1.55 $\pm$ 0.01} & { -0.34} \\
 & Tot. & { -221.08} & { -224.29 $\pm$ 0.12} & { +3.21} \\
\addlinespace
\bottomrule
\end{tabular}
\caption{Likelihood component breakdown at each model's $f_\tau=0.25$ MAP,
    with dust depletion, comparing the surrogate to a direct calculation with five different seeds, showing the mean and standard deviation. Det. = detection term, ULs = upper-limit term, LT = lifetime
    term, { Gas = gas-mass prior term,} Tot. = total log-likelihood (sum of the { four} components). s}
\label{tab:comp_dep}
\end{table}

\begin{table}
\centering
\small
{
\begin{tabular}{lrr}
\toprule
Model & Dust depletion & No depletion \\
\midrule
\texttt{VISC} & -259.5 & -385.1  \\
\texttt{MHD} & -250.5 & -380.7  \\
\texttt{VISC-BURST} & -241.0 & -354.5 \\
\texttt{MHD-BURST} & -244.0 & -368.7  \\
\texttt{VISC-REP} & -217.2 & -250.9 \\
\texttt{MHD-REP} & -214.5 & -215.9\\
\texttt{BRITTAIN} & -238.6 & -376.0  \\
\bottomrule
\end{tabular}}
\caption{\chg{Log-evidence $\ln Z$ (surrogate likelihood, $f_\tau = 0.25$) for each model family with dust depletion as a free parameter ($\sigma_\delta$) and without dust depletion.}}
\label{tab:evidence}
\end{table}

The most direct way to validate our surrogate for our purposes, apart the initial testing phase, is to compare with the direct calculation for the MAP parameters. Since the direct calculation is stochastic, as motivated the surrogate in the first place, we must estimate the uncertainties on the direct model. We therefore draw 5 random seeded direct calculations to compare with our surrogate for the fixed parameters, and calculate the uncertainty on the likelihood assessment based on these parameters. We are also only interested in validating the models which are successful, since wildly unsuccessful models could not be resolved by a surrogate mismatch. We therefore restrict our analysis to models which include dust depletion. 

The outcome of this analysis is shown in Table~\ref{tab:comp_dep}. 
Although several of our models have a $>2\sigma$ discrepancy between the surrogate and direct calculation, \chg{the discrepancy is below 5 for all but the two bursting models, for which the surrogate is optimistic by $+27$ (\texttt{MHD-BURST}) and $+32$ (\texttt{VISC-BURST}). \texttt{MHD-REP} and \texttt{VISC-REP} remain the best-fitting models ($\ln\mathcal{L} = -193.5$ and $-200.9$, respectively). The mismatch could suggest our surrogate is not performing well, contradicting our test results. However, these are  cases where the MAP is in strong tension with the data. In these cases, where physically reasonable solutions preclude a good fit, the nested sampling seeks out any way to find likelihood improvements. It does so by finding regions where the surrogate performs poorly in the most favourable way to reproduce the data. In this case, this is achieved by moving to a corner of the prior (where 6 of 11 parameters are near the prior edge, see Section~\ref{app:posteriors}), where the surrogate extrapolates from existing samples. More broadly, disagreement between surrogate and direct calculations in excess of the expected range from the validation for the MAP parameter model serves as an indicator for ruling out a model family.}

Ultimately, none of our conclusions regarding our best fit models change when adopting the likelihood from the direct calculations. 

\section{Nested sampling posteriors}
\label{app:posteriors}

Since posteriors of an incorrect model are not very useful, we show the posteriors of \texttt{VISC-REP} and \texttt{MHD-REP} with dust depletion, the model families we regard as the most plausible (Section~\ref{sec:results}). We have recovered fairly clean posteriors given the complexity of the data and model, with few strong covariances. 
There are however some parameters that are close to the edges of our priors. In a sense, this is not a problem: we have deliberately chosen prior ranges that are physically reasonable. 
However, the posterior distributions need to be interpreted with the view that they are sensitive to some degree on this choice of prior. A full list of MAP parameters for our models, and an indication of whether they sit close to the edge of our prior, is shown in Table~\ref{table:MAP_values}.

\begin{figure*}
    \centering
    \includegraphics[width=\textwidth]{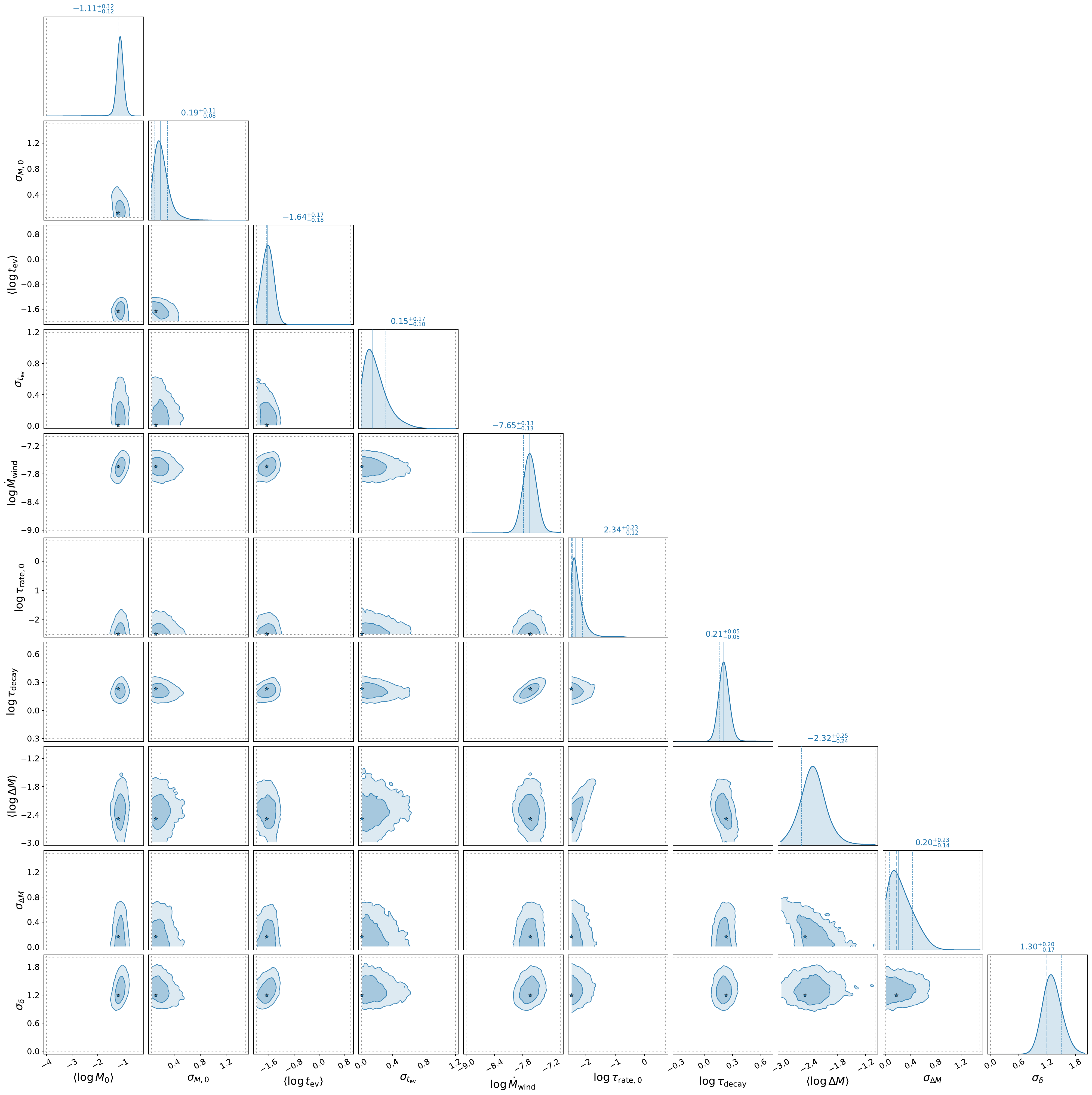}
    \caption{Corner plot of the posteriors from our nested sampling exploration for the \texttt{VISC-REP} model family.}
    \label{fig:corner_visc_replenished}
\end{figure*}

The only parameters of the \texttt{VISC-REP} model family for which the MAP is close to the edge of the prior range are \chg{the population scatters $\sigma_{M,0}$ and $\sigma_{\tev}$, and the replenishment rate timescale $\tau_\mathrm{rate,0}$. The latter favours low values,} which suggest a continuous supply of material rather than short-lived late-stage infall events would be favoured.

\begin{figure*}
    \centering
    \includegraphics[width=\textwidth]{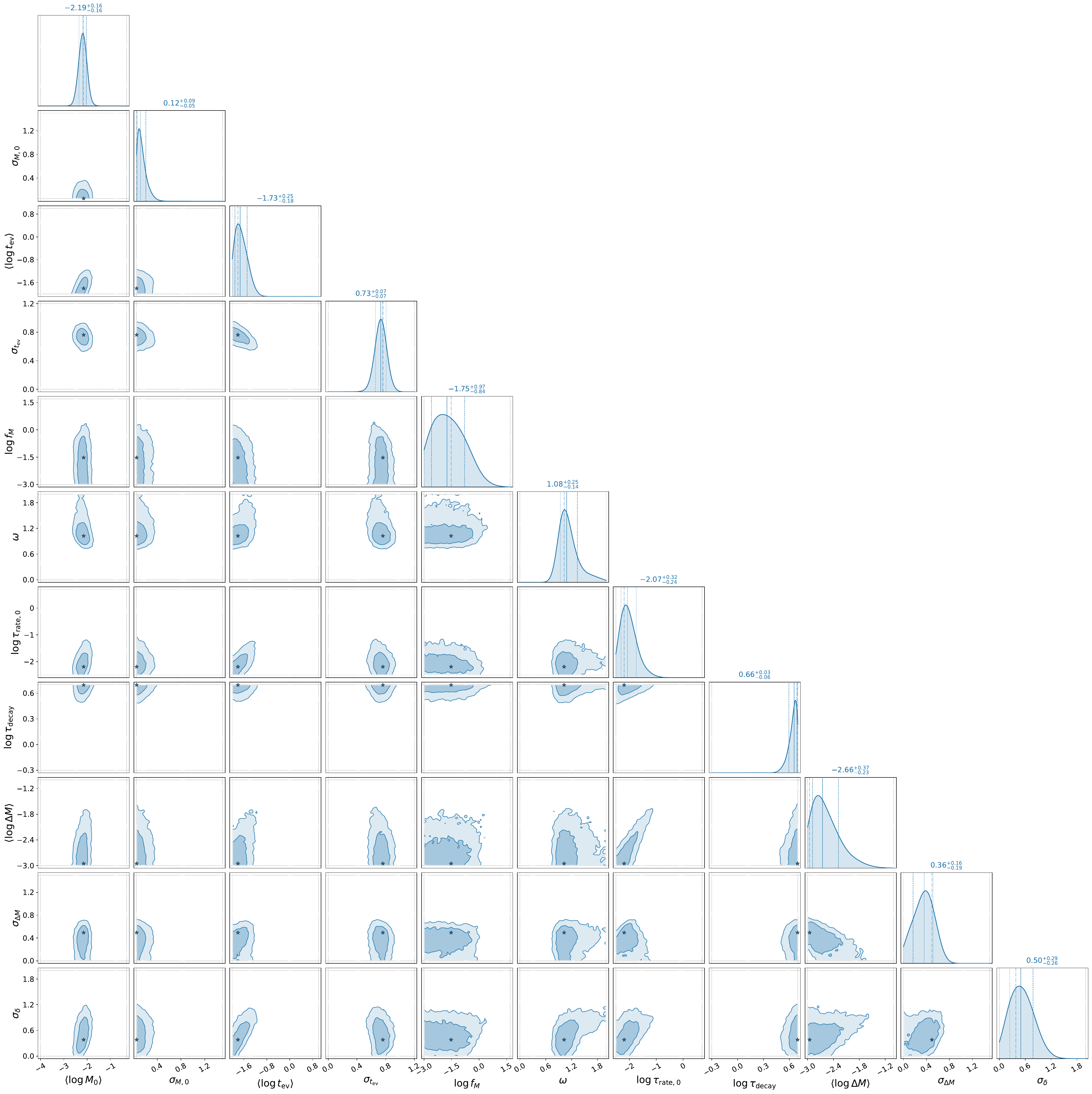}
    \caption{As in Figure~\ref{fig:corner_visc_replenished} but for the \texttt{MHD-REP} model family.}
    \label{fig:corner_mhd_replenished}
\end{figure*}

\begin{table*}
\begin{center}
\small
\begin{minipage}[t]{0.48\textwidth}
\centering
\begin{tabular}{llrr}
\toprule
Model & Parameter & MAP value & 1$\sigma$ range \\
\midrule
\texttt{VISC} & $\langle\log M_0\rangle$ & \textcolor{red}{{ -0.301}} & { $[-0.386, -0.311]$} \\
 & $\sigma_{M,0}$ & \textcolor{red}{{ 0.064}} & { $[0.066, 0.161]$} \\
 & $\langle\log t_{\rm ev}\rangle$ & { -0.646} & { $[-0.805, -0.639]$} \\
 & $\sigma_{t_{\rm ev}}$ & \textcolor{red}{{ 0.035}} & { $[0.033, 0.170]$} \\
 & $\log\dot{M}_{\rm wind}$ & { -7.381} & { $[-7.514, -7.395]$} \\
 & $\sigma_{\delta}$ & \textcolor{red}{{ 1.985}} & { $[1.778, 1.973]$} \\
\addlinespace
\texttt{VISC-BURST} & $\langle\log M_0\rangle$ & { -0.630} & { $[-0.598, -0.417]$} \\
 & $\sigma_{M,0}$ & \textcolor{red}{{ 0.076}} & { $[0.066, 0.133]$} \\
 & $\langle\log t_{\rm ev}\rangle$ & { -0.966} & { $[-0.967, -0.801]$} \\
 & $\sigma_{t_{\rm ev}}$ & \textcolor{red}{{ 0.015}} & { $[0.014, 0.120]$} \\
 & $\log\dot{M}_{\rm wind}$ & \textcolor{red}{{ -8.939}} & { $[-8.919, -8.497]$} \\
 & $\log\tau_{\rm rate,0}$ & { -1.969} & { $[-1.985, -1.560]$} \\
 & $\log\tau_{\rm decay}$ & { 0.348} & { $[0.366, 0.556]$} \\
 & $\langle\log\Delta M\rangle$ & \textcolor{red}{{ -2.986}} & { $[-2.959, -2.565]$} \\
 & $\sigma_{\Delta M}$ & \textcolor{red}{{ 0.016}} & { $[0.013, 0.184]$} \\
 & $\log\tau_{\rm burst}$ & \textcolor{red}{{ -0.953}} & { $[-0.987, -0.906]$} \\
 & $\sigma_{\delta}$ & { 1.631} & { $[1.527, 1.877]$} \\
\addlinespace
\texttt{VISC-REP} & $\langle\log M_0\rangle$ & { -1.191} & { $[-1.229, -0.998]$} \\
 & $\sigma_{M,0}$ & \textcolor{red}{{ 0.118}} & { $[0.102, 0.299]$} \\
 & $\langle\log t_{\rm ev}\rangle$ & { -1.667} & { $[-1.824, -1.469]$} \\
 & $\sigma_{t_{\rm ev}}$ & \textcolor{red}{{ 0.008}} & { $[0.047, 0.312]$} \\
 & $\log\dot{M}_{\rm wind}$ & { -7.641} & { $[-7.781, -7.518]$} \\
 & $\log\tau_{\rm rate,0}$ & \textcolor{red}{{ -2.491}} & { $[-2.458, -2.112]$} \\
 & $\log\tau_{\rm decay}$ & { 0.231} & { $[0.159, 0.261]$} \\
 & $\langle\log\Delta M\rangle$ & { -2.486} & { $[-2.560, -2.065]$} \\
 & $\sigma_{\Delta M}$ & { 0.168} & { $[0.057, 0.430]$} \\
 & $\sigma_{\delta}$ & { 1.194} & { $[1.132, 1.500]$} \\
\addlinespace
\texttt{BRITTAIN} & $\langle\log M_0\rangle$ & \textcolor{red}{{ -0.341}} & { $[-0.409, -0.321]$} \\
 & $\sigma_{M,0}$ & \textcolor{red}{{ 0.050}} & { $[0.061, 0.162]$} \\
 & $\langle\log t_{\rm ev}\rangle$ & -0.748 & { $[-0.864, -0.636]$} \\
 & $\sigma_{t_{\rm ev}}$ & \textcolor{red}{{ 0.005}} & { $[0.028, 0.239]$} \\
 & $\langle\log \AFUV\rangle$ & { -4.794} & { $[-4.914, -4.701]$} \\
 & $\sigma_{\rm FUV}$ & { 1.135} & { $[0.819, 1.222]$} \\
 & $\sigma_{\delta}$ & \textcolor{red}{{ 1.922}} & { $[1.649, 1.937]$} \\
\addlinespace
\bottomrule
\end{tabular}
\end{minipage}
\hfill
\begin{minipage}[t]{0.48\textwidth}
\centering
\begin{tabular}{llrr}
\toprule
Model & Parameter & MAP value & 1$\sigma$ range \\
\midrule
\texttt{MHD} & $\langle\log M_0\rangle$ & \textcolor{red}{{ -0.372}} & { $[-0.459, -0.347]$} \\
 & $\sigma_{M,0}$ & \textcolor{red}{{ 0.050}} & { $[0.066, 0.214]$} \\
 & $\langle\log t_{\rm ev}\rangle$ & { -0.256} & { $[-0.304, -0.137]$} \\
 & $\sigma_{t_{\rm ev}}$ & { 0.478} & { $[0.400, 0.513]$} \\
 & $\log f_M$ & { -2.693} & { $[-2.732, -1.584]$} \\
 & $\omega$ & { 0.484} & { $[0.411, 0.615]$} \\
 & $\sigma_{\delta}$ & { 1.892} & { $[1.630, 1.932]$} \\
\addlinespace
\texttt{MHD-BURST} & $\langle\log M_0\rangle$ & \textcolor{red}{{ -0.388}} & { $[-0.434, -0.336]$} \\
 & $\sigma_{M,0}$ & \textcolor{red}{{ 0.050}} & { $[0.055, 0.101]$} \\
 & $\langle\log t_{\rm ev}\rangle$ & { -0.234} & { $[-0.385, -0.126]$} \\
 & $\sigma_{t_{\rm ev}}$ & { 0.505} & { $[0.408, 0.608]$} \\
 & $\log f_M$ & \textcolor{red}{{ -2.816}} & { $[-2.799, -1.712]$} \\
 & $\log\tau_{\rm rate,0}$ & { -2.023} & { $[-2.092, -1.712]$} \\
 & $\log\tau_{\rm decay}$ & \textcolor{red}{{ 0.664}} & { $[0.595, 0.685]$} \\
 & $\langle\log\Delta M\rangle$ & \textcolor{red}{{ -2.955}} & { $[-2.962, -2.664]$} \\
 & $\sigma_{\Delta M}$ & \textcolor{red}{{ 0.005}} & { $[0.017, 0.165]$} \\
 & $\log\tau_{\rm burst}$ & { -0.864} & { $[-0.870, -0.421]$} \\
 & $\sigma_{\delta}$ & { 1.666} & { $[1.577, 1.905]$} \\
\addlinespace
\texttt{MHD-REP} & $\langle\log M_0\rangle$ & { -2.148} & { $[-2.348, -2.030]$} \\
 & $\sigma_{M,0}$ & \textcolor{red}{{ 0.054}} & { $[0.069, 0.209]$} \\
 & $\langle\log t_{\rm ev}\rangle$ & { -1.804} & { $[-1.909, -1.483]$} \\
 & $\sigma_{t_{\rm ev}}$ & { 0.762} & { $[0.658, 0.806]$} \\
 & $\log f_M$ & { -1.526} & { $[-2.589, -0.787]$} \\
 & $\omega$ & { 1.024} & { $[0.938, 1.332]$} \\
 & $\log\tau_{\rm rate,0}$ & { -2.191} & { $[-2.307, -1.743]$} \\
 & $\log\tau_{\rm decay}$ & \textcolor{red}{{ 0.696}} & { $[0.594, 0.687]$} \\
 & $\langle\log\Delta M\rangle$ & \textcolor{red}{{ -2.953}} & { $[-2.887, -2.284]$} \\
 & $\sigma_{\Delta M}$ & { 0.494} & { $[0.166, 0.516]$} \\
 & $\sigma_{\delta}$ & { 0.382} & { $[0.241, 0.782]$} \\
\addlinespace
\bottomrule
\end{tabular}
\end{minipage}
\end{center}
\caption{{Maximum-a-posteriori (MAP) values and marginalised posterior $1\sigma$ (16th--84th percentile) ranges from our nested sampling parameter space exploration for each model family. Values in {red} are within 5\% of the sampled prior edge on that parameter.}}
\label{table:MAP_values}
\end{table*}

%%%%%%%%%%%%%%%%%%%%%%%%%%%%%%%%%%%%%%%%%%%%%%%%%%

\end{appendix}
\end{document}